\documentclass[aps,reprint,
superscriptaddress,floatfix,longbibliography,footinbib]{revtex4-1}
\usepackage{mathtools}
\usepackage{amsfonts}
\usepackage{amsmath}
\usepackage{amssymb}
\usepackage{physics}
\usepackage{float}
\usepackage{bbold}
\usepackage[version=4]{mhchem}
\usepackage{hyperref}
\usepackage{xcolor}
\usepackage{lipsum}
\usepackage{xspace} 
\usepackage[rightcaption]{sidecap}
\usepackage{diagbox}

\usepackage{tabularray}
\UseTblrLibrary{booktabs}

\hypersetup{
   colorlinks=true,
   linkcolor=blue,
   filecolor=blue, 
   citecolor=blue,
   urlcolor=blue,
}
\usepackage[doipre={DOI:~}]{uri}

\newcommand{\ex}[1]{{\langle #1 \rangle}}

\newcommand{\mbf}{\mathbf}

\newcommand{\acceptedshots}{295}

\begin{document}

\title{Imaging spin-glass formation one flip at a time}

\author{David Atri Schuller}
\affiliation{Department of Applied Physics, Stanford University, Stanford, CA 94305, USA}
\affiliation{E.~L.~Ginzton Laboratory, Stanford University, Stanford, CA 94305, USA}
\author{Giulia Z.~Socolof}
\affiliation{Department of Applied Physics, Stanford University, Stanford, CA 94305, USA}
\affiliation{E.~L.~Ginzton Laboratory, Stanford University, Stanford, CA 94305, USA}
\author{Deven P.~Bowman}
\affiliation{E.~L.~Ginzton Laboratory, Stanford University, Stanford, CA 94305, USA}
\affiliation{Department of Physics, Stanford University, Stanford, CA 94305, USA}
\author{Rin Kuroda}
\affiliation{Department of Applied Physics, Stanford University, Stanford, CA 94305, USA}
\affiliation{E.~L.~Ginzton Laboratory, Stanford University, Stanford, CA 94305, USA}
\author{Surya Ganguli}
\affiliation{Department of Applied Physics, Stanford University, Stanford, CA 94305, USA}
\author{Sarang Gopalakrishnan}
\affiliation{Department of Electrical and Computer Engineering, Princeton University, Princeton, NJ 08544, USA}
\author{Jonathan Keeling} 
\affiliation{SUPA, School of Physics and Astronomy, University of St. Andrews, St. Andrews KY16 9SS, United Kingdom}
\author{Brendan P.~Marsh}
\affiliation{JILA, University of Colorado and National Institute of Standards and Technology, and Department of Physics, University of Colorado, Boulder, Colorado 80309, USA}
\author{Benjamin L.~Lev}
\affiliation{Department of Applied Physics, Stanford University, Stanford, CA 94305, USA}
\affiliation{E.~L.~Ginzton Laboratory, Stanford University, Stanford, CA 94305, USA}
\affiliation{Department of Physics, Stanford University, Stanford, CA 94305, USA}

\date{\today}

\begin{abstract}

Glasses, including those occurring in frustrated magnets, are many-body systems whose dynamics freeze in a rugged energy landscape~\cite{Debenedetti2001sla,Binder1986sge}. Mean-field theory predicts that, in equilibrium, the configurations of a spin glass organize into a tree-like ultrametric hierarchy~\cite{Parisi1979ino,Mezard1984not,Rammal1986ufp,Charbonneau2023sgt}, a structure recently observed statically from spin microstates~\cite{Kroeze2025dor,Marsh2025mcq} and from photonic mode ensembles~\cite{Ghofraniha2026uae}. Glassy dynamics has been imaged microscopically~\cite{Weeks2000tdi,Saccone2022doo}, but ultrametricity has never been watched as it emerges in time. Here we do so by nondestructively imaging the fifteen spins of a cavity-mediated spin glass~\cite{Kroeze2025dor,Marsh2025mcq,Marsh2026ham} every twenty-five microseconds, across hundreds of glass replicas throughout its ten-millisecond-scale lifetime. We find that a hierarchy is established soon after driving the spins through the glass transition, but then the dynamics proceed by sparse single-spin flips that split, translate, and merge its branches. In this way, the occupied configurations can branch, replica by replica, into the ultrametric structure~\cite{Katzgraber2009uac}, even though the glass is driven and dissipative. The branching results from weakly constrained spins, while a rigid backbone~\cite{Roma2013bso} of strongly constrained spins, predicted from the measured couplings, does not branch after it orders. The hierarchical picture behind rejuvenation and memory in spin glasses~\cite{Lederman1991dis,Vincent2007ara} can now be tested spin flip by spin flip. Because this spin glass also stores associative memories~\cite{Hopfield1982nna,Marsh2026ham}, monitoring its dynamics connects glass formation to neural computation on rugged energy landscapes.
\end{abstract}

\maketitle

A spin glass is a magnet with quenched disorder: Couplings between spins are fixed at randomly signed values and frustrate one another, so that no spin configuration can satisfy every bond~\cite{Edwards1975tos,Binder1986sge}. Below the glass transition of the paradigmatic Sherrington--Kirkpatrick (SK) model~\cite{Sherrington1975smo,Parisi1979ino}, wherein the spins are connected all-to-all, the spin configurations of system copies, or replicas, organize into a tree-like hierarchy~\cite{Parisi1979ino,Mezard1984not,Rammal1986ufp,Charbonneau2023sgt}. The hierarchy is ultrametric: Among any three replicas, the two largest of the three pairwise distances between their spin configurations, measured by how many spins differ, are equal (the strong triangle inequality). This means that replicas can be represented as the leaves of a tree whose branch heights are the distances between them. This hierarchy is the geometric content of replica symmetry breaking~\cite{Parisi1979ino,Mezard1984not}, the mean-field solution in which identical copies of a spin glass settle into many valleys of the free-energy landscape~\cite{Parisi1983opf,Parisi2023nlm}. The same organization arises in the theory of optimization, inference, and neural networks~\cite{Mezard2002aaa,Mezard2009ipa,Hopfield1982nna,Charbonneau2023sgt,Yamamura2024gla,Ghimenti2026gad}, where it relates to how hard a problem is and which solution a dynamical process finds.

\begin{figure*}[t!]
    \centering
    \includegraphics[width=0.95\linewidth]{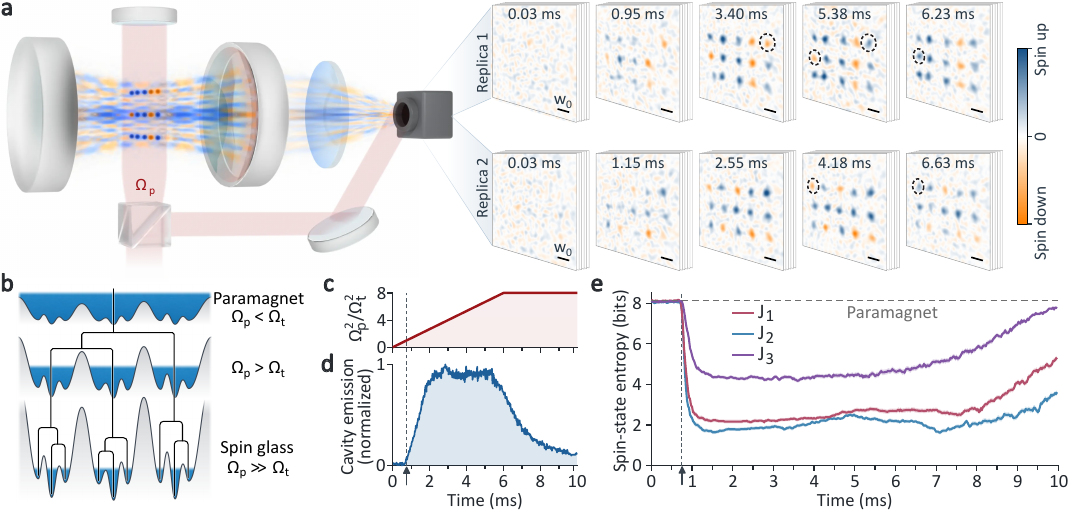}
    \caption{\textbf{Experimental system and glassy organization.} \textbf{a}, Individual atomic gases (blue and orange spheres) are placed inside a degenerate optical cavity and transversely driven by a pump laser (red) with coupling strength $\Omega_p$. Scattered light populates the cavity modes, with blue (orange) indicating the field phase 0 ($\pi$). Emitted cavity light is holographically imaged with a high-speed camera using a local-oscillator field derived from the transverse pump to measure spin states. A gallery of individual frames shows the evolution of the spin state for two typical trajectories for disorder realization $\mathbf{J}_1$. Three events are circled in which down spins (orange) flip to up spins (blue). The scale bar is the TEM$_{00}$ waist, $w_0=35~\mu$m. \textbf{b}, Schematic depiction of a corrugated glassy energy landscape featuring many distinct local minima. Vertical axis is energy, horizontal is spin configuration. Spin-glass order emerges above a threshold strength $\Omega_t$.  A dendrogram is overlaid to indicate the hierarchical structure of the landscape.  \textbf{c}, Transverse pump ramp schedule. Threshold is reached at $\sim$0.75~ms, indicated by an arrow here and in panels d and e. \textbf{d}, Total intensity of cavity emission normalized to its maximum for replica 1. \textbf{e}, Shannon entropy of the spin configurations versus time for the three disorder realizations $\mathbf{J}$ studied here. Paramagnetic limit for our sample size is indicated by the horizontal dashed line; see~\cite{Supp} for explanation.  Error less than line thickness here and in Fig.~\ref{fig:Fig4}b~\cite{Supp}.}
    \label{fig:Fig1}
\end{figure*}

Whether any \textit{physical} spin glass is organized this way has been, for four decades, a question that neither theory nor simulation can definitively answer~\cite{Stein2013sga}; see~\cite{Fisher1988ebo} for a rival prediction. The mean-field ultrametricity result is a theorem~\cite{Panchenko2013tsm} about an idealized SK-like model with all-to-all couplings in equilibrium, whereas a physical glass is finite, has structured rather than independent couplings, and does not equilibrate on any accessible timescale. Simulations confirm ultrametricity in the mean-field model~\cite{Bhatt1989uit} and in models that interpolate toward short-range interactions~\cite{Katzgraber2009uac}, but they cannot settle whether it survives under experimentally relevant dynamics~\cite{Katzgraber2001mcs,Yucesoy2012eon}. Because one cannot yet interrogate a bulk magnet spin by spin, its replicas cannot be compared, and thus replica symmetry breaking has been tested in real materials only indirectly, through macroscopic response~\cite{Herisson2002fro}. Glassy nanomagnet arrays have been imaged~\cite{Saccone2022doo}, but replicas were not compared. Observing the hierarchy, rather than inferring it, was achieved only recently, in systems whose every spin or spin-like mode can be read out, and then only statically from spin-configuration-resolved measurements in a driven, dissipative cavity QED spin glass~\cite{Kroeze2025dor,Marsh2025mcq,Marsh2026ham} and mode-resolved measurements in random lasers~\cite{Ghofraniha2026uae}. 

How the hierarchy dynamically emerges, spin flip by spin flip, has remained experimentally unexplored and can be simulated only within an assumed model of the dynamics~\cite{Cugliandolo1994oto,Franz2000uit,Zhang2023trs}. 
Equilibrium theory predicts the existence of this hierarchy but not how it forms: That depends on the dynamics a given physical spin glass actually follows, which need not be thermal and which only experiment can reveal. We now do so through the time-resolved imaging of spins in our multimode cavity QED spin glass platform~\cite{Kroeze2025dor,Marsh2025mcq,Marsh2026ham}; see Fig.~\ref{fig:Fig1}a. The key advance is the incorporation of a fast camera that images the individual spins much faster than they interact. This enables us to watch how the spin configurations evolve through the rugged energy landscape.

The spin glass may be described by a driven-dissipative, transverse-field Ising model with frustrated effective spins~\cite{Marsh2021eam,Marsh2024ear,Hosseinabadi2024ffe}. The landscape is depicted in Fig.~\ref{fig:Fig1}b as a rugged lake bottom. The pooling of water symbolizes the distribution of spin configurations at three transverse pump strengths $\Omega_p$. At low $\Omega_p$, the configuration distribution is highly entropic---water fills the lake to the brim. This is the paramagnetic ``pre-organization" regime of Fig.~\ref{fig:Fig1}e that lasts until threshold. The energy landscape deepens as $\Omega_p$ increases through the glass transition.  We expect this to cause the spin distribution to fragment and localize into basins near local minima; the resulting configurations form the leaves of the hierarchical tree.  (In thermally driven systems, by contrast, the water level lowers as temperature decreases while the landscape depth remains fixed.)

\begin{figure*}
    \centering
    \includegraphics[width=\linewidth]{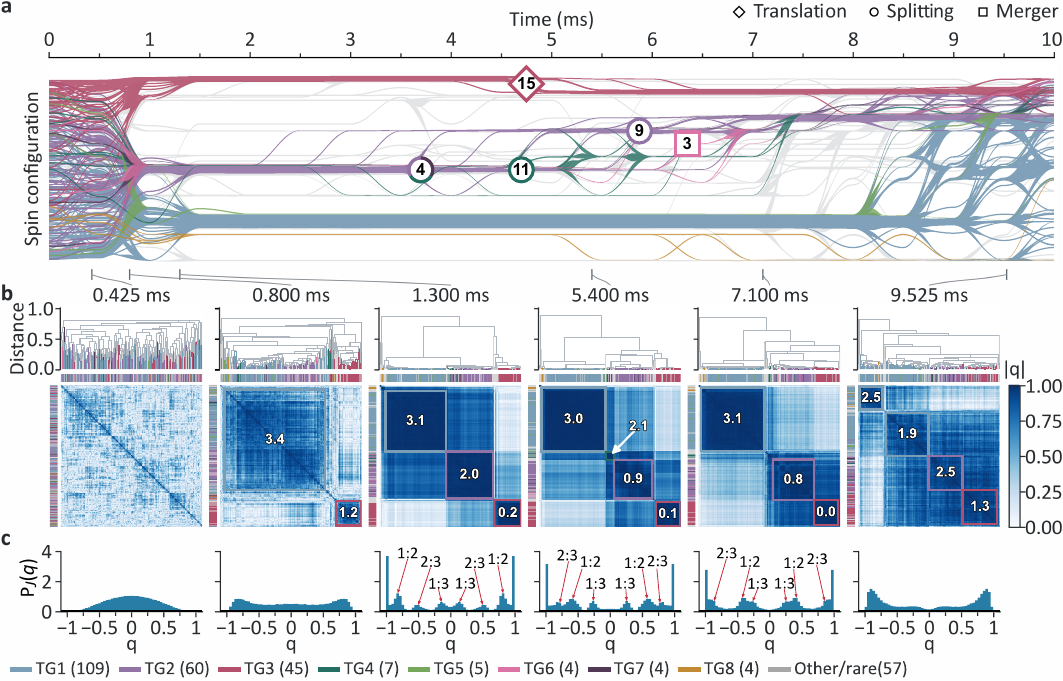}
    \caption{\textbf{Temporal flow of hierarchical organization for $\mathbf{J}_1$.} \textbf{a}, Visualization of how trajectories flow in spin configuration space versus time (frame intervals downsampled to 0.5~ms~\cite{Supp}). This 1D projection is calculated using the graph analysis package \textit{NetworkX}~\cite{Hagberg2008ens}; see~\cite{Supp} for details. Groups of trajectories (TGs) with the same spin-flip patterns and final spin configuration are identically colored.   Legend at bottom labels the TGs with the number of trajectories in each out of \acceptedshots~total. Numbers within symbols indicate the particular spin responsible for hierarchical tree branch translation (diamond), splitting (circle), or merger (square).  \textbf{b}, The time-resolved overlap matrix $q_{\alpha \beta}(t)$ for select time slices. Replica indices are reordered at every time based on a hierarchical clustering algorithm~\cite{Supp}, with colored markers indicating TG membership. The average Hamming distance to the nearest local minimum is indicated for the well-populated TGs. Above each matrix is a dendrogram, similarly colored, representing the overlap distance $d$ between replicas. \textbf{c}, The spin overlap distribution $P_J(q)$ for each time slice. The red arrows indicate peaks dominated by the overlaps between TG pairs labeled by their indices ``a:b". See~\cite{Supp} for flow maps and overlaps for $\mathbf{J}_2$ and $\mathbf{J}_3$.}
    \label{fig:Fig2}
\end{figure*}

The experiment that allows us to watch how this happens is depicted in Fig.~\ref{fig:Fig1}a. An array of 15 atomic gases is trapped with optical tweezers inside an optical cavity whose 1.22-cm length is tuned to a multimode resonance~\cite{Guo2019eab,Marsh2025mcq}. Each gas serves as a spin network node and contains ${\sim}10^5$ $^{87}$Rb partially Bose-condensed atoms; see~\cite{Supp} for details. Above a threshold strength, $\Omega_t$, the pump, 97.2 GHz red-detuned from the 780-nm transition, drives each atomic gas into one of two possible 2D checkerboard density-wave patterns via a Hepp-Lieb-Dicke superradiant transition~\cite{Kirton2018itt,Mivehvar2021cqw}.  We treat the patterns as a collective Ising spin $\hat{S}_i^x$ for each atomic gas~\cite{Marsh2025mcq}. Meanwhile, photons from the pump, red-detuned 14~MHz from the cavity, scatter off the atomic gases to populate the thousands of cavity modes that are frequency degenerate.  The resulting multimode cavity field serves two roles. 1) The phase (0 or $\pi$) of the field component local to each gas is coupled to its spin state (up or down)~\cite{Guo2019spa}. The phase of local field emission thereby carries information about the spin configuration at each moment, as shown in Fig.~\ref{fig:Fig1}a. 2) The portion of the field exchanged between gases mediates pairwise, sign-changing spin interactions $J_{ij}$~\cite{Guo2019spa}. This results in an all-to-all-coupled system with an effective Ising energy $E = -\sum_{i,j} J_{ij} \hat{S}_i^x \hat{S}_j^x$ in a transverse field $2E_R \hat{S}_i^z$; $E_R= h{\times}3.8$~kHz is the atomic recoil energy. The connectivity matrix elements $J_{ij}$ set the quenched disorder realization of the spin glass~\cite{Kroeze2025dor} and are determined by the positions we choose to trap the atomic gases in the cavity midplane~\cite{Supp}. We employ three sets of randomly selected atomic positions to study three disorder realizations, $\mathbf{J}_1$, $\mathbf{J}_2$, and  $\mathbf{J}_3$; full data sets are in~\cite{Supp}.

To watch the formation dynamics, we linearly ramp the pump power (${\propto} \Omega_p^2$) over 6~ms to 8$\times$ past the spin glass transition threshold, where the interaction term overcomes the transverse energy~\cite{Kirton2018itt,Marsh2025mcq}; see Fig.~\ref{fig:Fig1}c. The cavity field emission is imaged every 25~$\mu$s for the $\sim$10-ms experiment, much faster than the interaction timescale at threshold, $h/2E_R = 133~\mu$s. 
Representative images from two experimental runs (each a replica trajectory~\cite{Marsh2024ear}) are shown in Fig.~\ref{fig:Fig1}a. 

Rerunning the experiment about 300 times with the same atomic trap positions, and hence the same initial $J_{ij}$ to within experimental uncertainty~\cite{Supp}, provides a trajectory ensemble for each $\mathbf{J}$. As plotted in Fig.~\ref{fig:Fig1}e, we track the evolution of spin configuration entropy for each $\mathbf{J}$.  We determine entropy from binarized spin amplitudes~\cite{Marsh2025mcq}, while the spin overlaps below use continuous amplitudes, normalized per replica~\cite{Supp}. Beyond threshold, we observe a precipitous entropy drop as the hierarchical structure emerges. This regime persists for up to five interaction times until the system reaches a low-entropy floor of slow (glassy) hierarchical reorganization. Last, spin heating sets in after 7--8~ms, likely caused by atomic spontaneous emission and motional dephasing. This significantly deteriorates the cavity emission signal as the glass melts toward a paramagnet once again; see Fig.~\ref{fig:Fig1}d.

We visualize how these replicas flow in spin configuration space in Fig.~\ref{fig:Fig2}a for disorder realization $\mathbf{J}_1$. Each curve tracks one replica's binary spin configuration (all 15 spins, each up or down) through time; the vertical axis is a  projection of this high-dimensional space. See~\cite{Supp} for the spin-flip detection and visualization methods. We observe that several groups of replicas emerge in the same spin configuration and undergo the same spin flips in nearly the same order. We call such sets of replicas ``trajectory groups'' (TGs), and their existence indicates that the dynamics at play cause replicas to navigate only a few paths down the rugged energy landscape towards local minima. 

We track how some groups merge when a spin flip causes two spin configurations to become equal. Moreover, a flip that occurs in some replicas but not others splits one TG into two, thereby adding a branch to the hierarchy. By contrast, a flip shared by every replica of a TG translates the branch intact and can re-attach it elsewhere in the hierarchy. A select number of each event type are indicated in Fig.~\ref{fig:Fig2}a.  At very early times, we see that the spin configuration distribution is delocalized, as expected for a paramagnet. At threshold, the spins organize and a majority of replicas fall into compact regions of configuration space. Soon after, we find three main TGs, which we label TG1--3 (colored blue, purple, and red in Fig.~\ref{fig:Fig2}a, respectively). TG1 is two spin flips from TG2 and six spin flips from TG3, while TG2 is four spin flips away from TG3. Following the number of spin flips separating TGs allows one to track the evolution of ultrametric relationships among them. Taking the three TGs above as an example, the two largest separations (4 and 6) are initially unequal, so this triplet is not ultrametric at early times. Later on, however, a green group (TG4) branches off from the purple TG, and by 7~ms, the purple and red TGs converge to within one spin flip, bringing the triple closer into an ultrametric relationship.

One might also ask how close each TG comes to the nearest low-energy local minimum of the landscape. In Fig.~\ref{fig:Fig2}b, we observe such distances to decrease for most TGs until heating begins---the trajectories evidently flow towards lower energy. (The driven-dissipative dynamics were predicted to be steepest descent based on a cavity-cooling effect~\cite{Marsh2021eam}, a conjecture experimentally explored in~\cite{AtriSchuller2026science}.) A notable exception is the blue TG. It remains three flips away because spin 9 has a strong self-interaction $J_{9,9}$ that prevents it from flipping to more optimally satisfy its couplings; see~\cite{Supp} for further discussion. The energies are calculated by taking into account that the landscape is not perfectly rigid throughout the system evolution~\cite{Supp}: Atomic gas movement causes a slight polaronic modification of the $J_{ij}$, as discovered in~\cite{Marsh2026ham}.  Nevertheless, this effect does not compromise spin glass order~\cite{Marsh2025mcq} and it is minimized in these data through use of tight tweezer traps~\cite{Supp}. Dynamical polaronic spin glass effects (which can enhance memory~\cite{Marsh2026ham,Gaudio2026spr}) will be explored in future work.

\begin{figure}[t!]
    \centering
    \includegraphics[width= \linewidth]{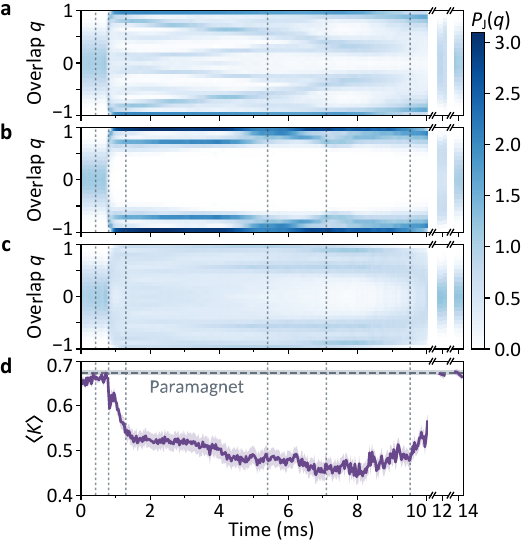}
    \caption{\textbf{Time evolution of the overlap and ultrametric correlations.} \textbf{a-c}, The time-resolved overlap distribution $P_J(q)$ for disorder configurations $\mathbf{J}_1$, $\mathbf{J}_2$, and $\mathbf{J}_3$, respectively. \textbf{d},  Mean value of the $K$-correlator over triples of replicas in three distinct spin configurations versus time for $\mathbf{J}_3$. The dashed horizontal line is $\langle K \rangle$ for the same number of replicas arranged at random~\cite{Supp}. Vertical dashed lines mark the time slices presented in Fig.~\ref{fig:Fig2}b,c. Error bands indicate 1-$\sigma$ uncertainty~\cite{Supp}.}
    \label{fig:Fig3}
\end{figure}

We can also trace the dynamical restructuring of the spin overlap matrix as a process arising from spin flips within TGs. Replica symmetry breaking predicts a hierarchical, diagonal block-like structure in the spin overlap matrix: $q_{\alpha \beta} = \boldsymbol{s}_{\alpha} {\cdot} \boldsymbol{s}_{\beta}$, where the (normalized) spins are indexed by the replica labels $\alpha$ and $\beta$~\cite{Parisi1979ino,Parisi1983opf,Mezard1984not}. Previous studies measured it once per experimental run over a longer integrated time after glass organization~\cite{Ghofraniha2026uae,Kroeze2025dor,Marsh2025mcq}. We find now that spin flips restructure it; see Fig.~\ref{fig:Fig2}b and c. Select time slices of $q_{\alpha \beta}(t)$ are plotted along with the associated dendrograms (cf.~Fig.~\ref{fig:Fig1}b) and their associated distribution of overlaps $P_J(q)$. The diagonal blocks visualize the pools of Fig.~\ref{fig:Fig1}b, and the off-diagonal elements their separations. At 0.8~ms (just above $\Omega_t$), two dominant blocks form, indicating the occupation of two big basins of the landscape. The small block primarily corresponds to the red TG, while the larger block is an amalgam of the blue, purple and green TGs.  As $\Omega_p$ increases past the 1-ms mark, blue and purple clusters cleave, resulting in clearer sub-structure within the upper left-hand block. As the purple TG undergoes the aforementioned spin flips, the lower right-hand, off-diagonal block between the purple and red groups grows in magnitude indicating a confluence of configuration. Meanwhile, the associated dendrogram structure shifts to reflect the change in overlap distance $d_{\alpha \beta} = 1 - |q_{\alpha \beta}|$. Further substructure arising from small TGs is also visible: see, e.g., the low-population green TG as it forms its own block near the matrix center at 5.4 and 7.1~ms. 

$P_J(q)$ distributions are also plotted below each overlap matrix. The interior peaks correspond to the off-diagonal correlations between replicas and shift and reorder during the period of slow evolution. Peaks near $q = \pm1$ correspond to pairs of replicas that find the same spin configuration at the same time (up to a global flip). (Finite size and noise broaden the peaks from the delta-functions expected in the thermodynamic limit~\cite{Parisi1983opf,Mezard1984rsb,Young1983ddo,Marsh2024ear,Kroeze2025dor}. Mean magnetization remains near zero throughout~\cite{Supp}.) Finally, heating causes the melting of the distribution back toward a diagonal matrix, or equivalently, a single peak at $q=0$.

Figures~\ref{fig:Fig3}a--c show $P_J(q)$ versus time for the three disorder realizations. In each, the paramagnetic peak at $q=0$ gives way at threshold to peaks near $q=\pm1$ and returns when heating melts the glass. The interior peaks shift when spins in TGs flip, and they differ markedly among the realizations: A few sharp peaks in $\mathbf{J}_1$, mostly one pair in $\mathbf{J}_2$, and nearly continuous support in $\mathbf{J}_3$. Sample dependence such as this is expected under replica symmetry breaking even in the thermodynamic limit~\cite{Mezard1984not,Mezard1984rsb}, where the continuous order parameter~\cite{Parisi1983opf} emerges only upon averaging over disorder.

We quantify ultrametricity with the $K$-correlator~\cite{Katzgraber2009uac}: For a triple of replicas, $K$ is the difference between the two largest of their three overlap distances $d$, in units of the standard deviation of $d$, and is zero for an ultrametric triple. Its average, $\langle K \rangle$, excludes triples with two replicas in the same spin configuration~\cite{Supp}. For $\mathbf{J}_3$, whose replicas occupy the most configurations (Fig.~\ref{fig:Fig1}e), $\langle K \rangle$ falls below the level of random configurations soon after threshold, indicating a nearly ultrametric arrangement, and remains there until heating ensues; see Fig.~\ref{fig:Fig3}d. We compare these data to mean-field trajectory simulations in~\cite{Supp}; these capture qualitative trends in $q_{\alpha\beta}(t)$ and $\langle K \rangle$, but do not reproduce the measured ensembles in detail. For $\mathbf{J}_1$ and $\mathbf{J}_2$, replicas occupy too few configurations for this test to be conclusive~\cite{Supp}.

\begin{figure}[t!]
    \centering
    \includegraphics[width=\linewidth]{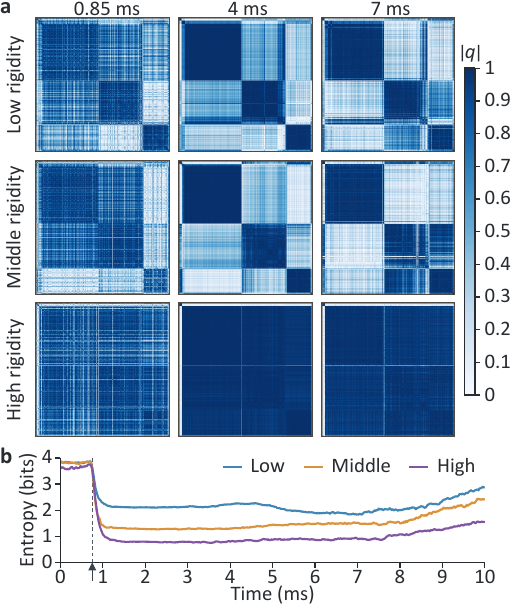}
    \caption{\textbf{Spin-rigidity-resolved overlaps and  entropy versus time.} \textbf{a}, Spin overlap matrices of $\mathbf{J}_1$ for the subset of spins that exhibit low, middle, and high rigidity, at three different times. For ease of comparison, the replica ordering has been fixed. \textbf{b}, Entropy (in bits) of each rigidity group versus time. Each has been averaged across all three disorder realizations. Vertical dashed line indicates threshold.}
    \label{fig:Fig4}
\end{figure}

To gain insight into why certain spins tend to drive the hierarchical structure formation, we can study the rigid backbone structure of each $\mathbf{J}$. A subset of spins whose relative orientations are the same in every low-energy configuration is considered to form a rigid backbone for the glass~\cite{Roma2010gst,Roma2013bso,Roma2021ctu}. They possess mutual bonds that significantly raise the minimum system energy when not satisfied. Thus, a hierarchical structure that evolves flip by flip during energy-minimizing dynamics is expected to branch through the remaining, weakly constrained spins~\cite{Roma2006sot}. However, identifying backbone spins is not as simple as evaluating the bond strengths. Previous numerical studies~\cite{Roma2010gst,Roma2013bso,Roma2021ctu} developed algorithms for identifying backbone structure from the connectivity matrix, while experimental investigations~\cite{Gilbert2016erd} identified an effective backbone from fluctuation analyses. Thanks to the microscopic accessibility of both the spin configurations and the connectivity matrix, we can predict the backbone from the measured $J_{ij}$ alone and then observe its dynamics to test that prediction.

To elucidate the relation between the rigid backbone and spin order, we group the $N=15$ system into three groups of five spins, ordered from least to most rigid. We calculate the rigidity of a bond as the energy difference between the true ground state and the next lowest-energy configuration with that bond flipped~\cite{Roma2013bso,Supp}. The rigidity of a spin is the sum of its bond rigidities. The overlap matrix at three different times for each rigidity group is plotted in Fig.~\ref{fig:Fig4}a. The high-rigidity-group matrix has simple structure, with all five spins finding the same spin configuration in most trajectories. The low- and middle-rigidity groups have a richer overlap structure, indicating that these spins explore more configurations during the dynamical evolution: The predicted backbone stays rigid, as in simulations of far larger thermal models~\cite{Roma2006sot}, and the hierarchy branches through the non-backbone spins. In Fig.~\ref{fig:Fig2}a, spins 11 and 15 are low rigidity, while 3, 4, and 9 are middle. This is quantified in Fig.~\ref{fig:Fig4}b, where we plot the disorder-averaged entropy versus time for each rigidity group. We observe that even at late times, the rigidity-resolved entropy curves maintain their ranking of high-to-low entropy for low-to-high rigidity. Moreover, the entropy of the low-rigidity group starts increasing earlier, suggesting that the backbone spins align not only to a robust state configuration upon organization, but also more readily resist the effect of heating. 

Watching each spin of the hundreds of replicas shows that the hierarchy depicted in Fig.~\ref{fig:Fig1}b is not built gradually in this driven-dissipative glass. Rather, in all three realizations, much of the organization forms within five interaction times of threshold. Thereafter, replicas follow a few shared trajectories along which single flips of weakly constrained spins split, translate, and merge branches. Faster ramps and smaller networks show similar organization dynamics~\cite{Supp}. We find that the couplings alone predict which spins stay rigid and which induce the branching, confirming in a physical spin glass what had only been tested in simulations~\cite{Roma2006sot}. Combining this high spatiotemporal spin resolution with local addressability~\cite{Marsh2026ham} will allow spin-resolved susceptibility measurements of aging, rejuvenation, and memory. Future work will add fully programmable connectivity and explore larger arrays~\cite{Manetsch2025ata}.

\noindent \textit{Note:} Ref.~\cite{AtriSchuller2026science} will explore the system's spin-flip energetics.

We are grateful for funding support from the Army Research Office (Grants \#W911NF261A017 and \#W911NF261A075) and Office of Naval Research (Grant \#N000142612219). D.P.B.~and B.L.L.~acknowledge support from the Q-NEXT DOE National Quantum Information Science Research Center. R.K.~acknowledges support from the Ezoe Memorial Recruit Foundation and the Japan Student Services Organization. Some of the computing for this project was performed on the Sherlock cluster. We would like to thank Stanford University and Stanford Research Computing for providing these computational resources. B.P.M. acknowledges support from an NRC Postdoctoral Research Associateship at NIST. J.K.~acknowledges support from EPSRC (Grant No. EP/Z533713/1).

\clearpage
\onecolumngrid

 \let\oldaddcontentsline\addcontentsline
        \renewcommand{\addcontentsline}[3]{}

\section*{Supplementary Information}
  \label{Supp}
  \let\addcontentsline\oldaddcontentsline

\setcounter{figure}{0}
\renewcommand{\thefigure}{S\arabic{figure}}
\renewcommand{\theHfigure}{S\arabic{figure}}

\tableofcontents

\subsection{Experimental details}
\label{SuppSec:ExperimentalDetails}

\subsubsection{Imaging cavity emission}
We employ a high-speed CMOS camera for acquiring images of the cavity field. We use the same spatial-heterodyne technique as previously employed in Refs.~\cite{Kroeze2025dor,Marsh2025mcq}, but we now record hundreds of frames per experimental run. In this work's experiments, each frame has either a 12 or 22-$\mu$s exposure time (depending on our chosen frame rate setting) and a spatial resolution of approximately 3~$\mu$m.  This is in contrast to Refs.~\cite{Kroeze2025dor,Marsh2025mcq} wherein we were limited to capturing only a single frame per experimental run, using an exposure time of 300--500~$\mu$s. Those works used a spatial resolution of about 1~$\mu$m. We use the larger 3-$\mu$m spatial resolution in the current study to maximize imaging speed given data transfer rate limitations; this spatial resolution is sufficient for determining spin states. Previous work trapped and imaged up to $N=25$ spins~\cite{Marsh2025mcq}, enabled by single-shot imaging with long exposure times.  Here, we limit the system size to $N=15$ to maintain a sufficient signal-to-noise ratio during the continuous, fast imaging we now implement.

Each experimental trajectory presented in the main text is comprised of 400 camera frames taken with a 40~kHz acquisition rate (22~$\mu$s exposure with 3~$\mu$s downtime). We continuously record images from $t=0$ to 10~ms, and thereafter we capture bursts of up to four frames every $\sim2~$ms to save memory while capturing relevant dynamics. For data using a shorter 1-ms-ramp time, the spin dynamics are faster, so we take 400 frames at the camera hardware-limited rate of 66~kHz (12~$\mu$s exposure with 3~$\mu$s idle between frames).

\subsubsection{Ultracold atom production} \label{sec: atom prod}

The production of rectilinear arrays of ultracold $^{87}\text{Rb}$ gases is described in previous work~\cite{Marsh2025mcq}. In summary, after an initial stage of cooling and trapping in a magneto-optical trap, a 1064-nm optical dipole trap (ODT) transports the atoms into the cavity and hands them off to a pair of orthogonally crossed ODTs, labeled XODT1 and XODT2. Initially, the XODTs are dithered to paint a 2D, flat-bottomed potential. Then they are slowly split to form an array of up to $3 \times 5$ sites where the XODTs cross. An ensemble of atoms is trapped at each site by the end of this splitting procedure. The optical power in these beams is exponentially ramped down to evaporatively cool the atoms to near the BEC transition temperature $T_c$. Atomic matter-wave coherence is not required for this work, but compact gases enhance the cavity-emitted signal. The positions of the array sites are chosen at random while not placing the gases too close to each other or too far from the cavity center. We discard replicas containing an initial array center-of-mass (COM) position that deviates from the intended one, as well as those that have a weak cavity emission (e.g., because the laser lock was poor). In addition, trajectories with peak spin amplitudes below two standard deviations of the mean are also discarded. 

We trap an average of $\sim$70,000 atoms at each site for $N=15$, which is more than previously~\cite{Marsh2025mcq}, so that the cavity emission signal is large enough to detect despite the shorter camera exposure time. After the initial gas of atoms has been split into an array and cooled, we compress the atomic gas at each site of the array by increasing the power in XODT1 (XODT2) by a factor of 3.6 (3.7). This is accomplished over a period of 35~ms, and is done to suppress the atomic motion associated with polaronic effects~\cite{Marsh2026ham} that arise in the spin glass phase. We are able to trap a similar number of atoms per site at each system size by adjusting the evaporative cooling ramp schedule. The XODT trap frequencies are chosen to achieve nearly equal numbers of atoms at each site. More specifically, the atomic gases have approximately the same width along the two orthogonal axes of the cavity's transverse plane, 7.5(0.6)~$\mu$m and 7.8(0.6)~$\mu$m.

In Table~\ref{tab:atom_number_trap_frequencies}, we provide the atom number and the XODT trap frequencies for a single disorder realization at each system size. 

\begin{table}[htbp]
    \centering
    \renewcommand{\arraystretch}{1.3}
    \setlength{\tabcolsep}{10pt}
    \begin{tabular}{|c|ccc|}
        \hline
        System size
        & Mean atoms per site $\times 10^3$
        & $f_{\mathrm{XODT1}}$ (Hz)
        & $f_{\mathrm{XODT2}}$ (Hz) \\
        \hline
        $N=4$  & 70(10) & 610(10) & 320(20) \\
        $N=8$  & 90(30)  & 610(20) & 310(20) \\
        $N=12$ & 70(10)  & 620(20) & 370(10) \\
        $N=15$ & 70(20)  & 550(30) & 340(20) \\
        \hline
    \end{tabular}
    \caption{Mean atom number per site and measured XODT trap frequencies for each system size. The numbers in parentheses after the mean atom numbers indicate the standard deviation across sites, while for the XODT trap frequencies they indicate fit uncertainty. The disorder realization is $\mathbf{J}_1$ for $N=15$.}
    \label{tab:atom_number_trap_frequencies}
\end{table}

Reference~\cite{Marsh2026ham} found that the $\mathbf{J}$ matrix can dynamically evolve due to ``polaronic" effects arising from spin-motion coupling between each atomic gas and the cavity field~\cite{Marsh2026ham}. Spin-glass order is known to be sensitive to random perturbations to the $\mathbf{J}$ matrix (a phenomenon known as $\mbf{J}$-chaos \cite{Bray1987cno, Aspelmeier2008bci}). Unlike random perturbations, our spin glass exhibits \textit{structured} modifications to the $\mbf{J}$ matrix that arise from these polaronic effects~\cite{Marsh2026ham}. In our current parameter regime, this effect modifies the $J_{ij}$ elements by an average of 27\% within a single trajectory. Regardless, these structured modifications to the $\mbf{J}$ matrix preserve spin glass order~\cite{Marsh2025mcq} and have even been shown to enhance associative-memory recall capacity in our system~\cite{Marsh2026ham}. Reference~\cite{Marsh2026ham} also showed that polaronic effects can be controlled by adjusting the XODT trap strengths. We employ high XODT trap strengths similar to those in Ref.~\cite{Marsh2026ham} to minimize polaronic effects in this study for simplicity, but we account for their effect in our fits and analyses, as described in Sec.~\ref{analysis}.

\subsection{Cavity QED spin glass model}\label{sec:theory}

We now summarize the effective spin model describing the cavity QED system; see~\cite{Marsh2025mcq} for details. The multimode cavity employed in this work is the same cavity geometry reported previously in Ref.~\cite{Marsh2025mcq}: We employ a ``4/7'' cavity geometry that is realized when the ratio of the cavity length $L$ and the mirror radius of curvature $R$ is $L/R = 2\sin^2(2\pi/7) \approx 1.22$, where $R=1$~cm for our cavity. The experiment operates in the dispersive cavity regime with a pump-cavity detuning $\omega_p - \omega_c = \Delta_c = -2 \pi \times 14 ~$MHz, where $\omega_p$ is the pump frequency and $\omega_c$ is the resonant frequency of the cavity. The cavity field loss rate is $\kappa=2\pi\times140(1)$~kHz~\cite{Marsh2025mcq}. The pump-atom detuning is $\Delta_A= -2\pi\times97.2$~GHz for the $^{87}$Rb $D_2$ transition at $\lambda= 780~$nm. We adiabatically eliminate the atomic excited state and the cavity modes to derive the effective spin Hamiltonian~\cite{Jager2022lme, Marsh2024ear}:

\begin{equation}\label{eq:AtomOnlyHam}
    H/\hbar = \omega_z \sum_{i=1}^N S_i^z - \frac{1}{4}\sum_{i,j=1}^N J_{ij}\big[S_i^x \big(\alpha_+ S_j^x +i\alpha_-S_j^y\big) +\mathrm{H.c.} \big],
\end{equation}
where 
\begin{equation}\label{eqn:alphas}
    \alpha_\pm = \frac{\Delta_C}{\Delta_C-\omega_z+i\kappa} \pm \frac{\Delta_C}{\Delta_C+\omega_z+i\kappa}.
\end{equation}
In our experimental parameter regime, $|\Delta_C|\gg\omega_z,\kappa$ and so $\alpha_+\approx2$, while $\alpha_-\approx2\omega_z/\Delta_C$ is small and can be neglected in the Hamiltonian. The $\alpha$ coefficients used here use the opposite sign as compared to Ref.~\cite{Marsh2024ear} for clarity. In this regime, the interaction term approaches the Ising form $\propto \sum_{ij}^N J_{ij}\hat{S}_i^x\hat{S}_j^x$ presented in the main text. The collective spin operators represent density-wave modulations of each atomic gas and are given by $\hat{S}_i^{x/y/z}  =  \sum_m ^ {N_A} \hat{\sigma}^{x/y/z} _m/2$, where $\sigma_m^{\alpha}$ are Pauli operators and $N_A$ is the number of atoms per site. The transverse field term $\omega_z=\hbar k^2/m$ is twice the atomic recoil frequency, where $k = 2 \pi / \lambda$ and $m$ is the atomic mass. $g_0 \approx 2 \pi \times 1.35$ MHz is the single-mode, single-atom coupling strength. The model exhibits a transition to a superradiant phase at a threshold pump power $\Omega_t ^2$~\cite{Marsh2024ear}, above which the cavity-mediated, Ising-interaction term dominates and the spins strongly polarize along $\hat{S}^x$. We include the effect of cavity dissipation using the Lindblad master equation $\dot{\rho} = -i [\hat{H}, \rho]/\hbar + \sum_{i=1}^N \mathcal{D}[\hat{C}_i]$, where $\mathcal{D}[\hat{C}]=2\hat{C}\rho\hat{C}^\dagger-\{\hat{C}^\dagger \hat{C},\rho\}$. The collapse operators are~\cite{Marsh2024ear}
\begin{equation}\label{eq:collapseOps}
\hat{C}_i = \frac{1}{2}\sqrt{\frac{\lambda_i \kappa}{|\Delta_C|}}
\sum_{j=1}^{N} \mathbf{v}_j^{i} \hat{S}_j^{x},
\end{equation}
where $\lambda_i\geq0$ and $\mathbf{v}_j^{i}$ are the $i$'th eigenvalue and eigenvector of the positive semidefinite interaction matrix $\mathbf{J}$. The elements of $\mbf{J}$ are given by 
\begin{equation}
\label{eq:Jij}
J_{ij} = \frac{ g_0^2 \Omega_p^2}{\Delta_A^2 |\Delta_C|} \int \rho_i(\mbf{r}) \rho_j(\mbf{r}') G\left(\mbf{r}, \mbf{r}' \right) d^2 \mbf{r}\, d^2\mbf{r}',
\end{equation}
where $\rho_i(\mbf{r}) =   \frac{1}{2\pi\sigma_x\sigma_y}
\exp\left[
-\frac{(x-x_i)^2}{2\sigma_x^2}
-\frac{(y-y_i)^2}{2\sigma_y^2}
\right]$ is a normalized Gaussian atomic distribution centered at $\mbf{r}_i = 
(x_i, y_i)$ in the cavity midplane. Although a bimodal distribution consisting of Thomas-Fermi and Gaussian terms is more accurate in describing the atomic profiles, the profiles are well-approximated by Gaussian functions due to the low BEC fraction~\cite{Kroeze2023hcu}.  $G\left(r, r^{\prime}\right)$ is the $4/7$ cavity Green's function, which takes the following form in the limit of ideal mode degeneracy~\cite{Marsh2025mcq}:
\begin{equation}
\label{eq:Greens}
    G(\mbf{r},\mbf{r}') = \frac{\pi}{14}\delta\left(\frac{\mbf{r}-\mbf{r}'}{w_0}\right) +   \frac{1}{7}\sum_{\nu=1}^3\frac{1}{\sin(2\nu\pi/7)} \sin\left[ \frac{2\nu\pi}{7} + \frac{\mbf{r}^2 + {\mbf{r}'}^2}{\tan(2\nu\pi/7)w_0^2} - \frac{2 \mbf{r}\cdot\mbf{r}'}{\sin(2\nu\pi/7)w_0^2}\right], 
\end{equation}
where $w_0 = 35$~$\mu$m is the waist of the fundamental cavity mode. The sign-changing nature of the Green's function enables frustration between spins.

Our holographic imaging technique implements the weak, continuous measurement of the spins. The pump beam interferes with emitted cavity light on the camera~\cite{Guo2019spa}, realizing homodyne detection of the cavity field~\cite{Marsh2024ear}. Expectation values of general observables $\hat A$ evolve under this homodyne detection scheme according to the It\^o differential equation~\cite{Marsh2024ear}
\begin{equation}\label{eq:EOM}
\begin{aligned}
d\langle \hat A\rangle
&= \frac{i}{\hbar}\langle[\hat H,\hat A]\rangle\,dt  + \sum_i \Big[
  \big(2\langle \hat C_i^\dagger \hat A \hat C_i\rangle
  - \langle \hat C_i^\dagger \hat C_i \hat A\rangle
  - \langle \hat A \hat C_i^\dagger \hat C_i\rangle\big)dt \\
&\qquad\qquad\qquad\qquad\qquad + \sqrt{2}\big(\langle \hat C_i^\dagger \hat A\rangle
  - \langle \hat C_i^\dagger\rangle\langle \hat A\rangle + \langle \hat A \hat C_i\rangle
  - \langle \hat A\rangle\langle \hat C_i\rangle \big)dW_i
\Big].
\end{aligned}
\end{equation}
Above, $\hat{C}_i$ are the collapse operators given in Eq.~\eqref{eq:collapseOps} and each $dW_i$ is an independent, real-valued Wiener increment with $dW_idW_j=\delta_{ij}dt$. Each independent realization of the stochastic Wiener increments yields an independent spin trajectory corresponding to a replica of the spin glass~\cite{Marsh2024ear}. These equations serve as the basis for numerical simulations presented in Sec.~\ref{sec:sims}.

The emitted cavity field $F(\mbf{r},t)$ is determined by the instantaneous spin configuration. The expectation value of the total field can be written as a sum of contributions from each spin~\cite{Marsh2025mcq}:
\begin{equation}
\label{eq:ForwardCavField}
\langle F(\mathbf{r},t) \rangle =  \frac{g_0 \Omega}{\Delta_A \Delta_C} \sum_{i=1} ^N \langle \hat{S}_i ^x \rangle(t) \int d^2 \mathbf{r}' \rho_i (\mathbf{r}') G\left(\mathbf{r}, \mathbf{r}^{\prime}\right).
\end{equation}
We fit the emitted field to determine each spin trajectory $\langle \hat{S}_i ^x \rangle(t)$ using the known forms of $\rho(\mathbf{r}')$ and $G\left(\mathbf{r}, \mathbf{r}^{\prime}\right)$, as discussed below. 

\subsection{Data analysis}\label{analysis}

\subsubsection{Spin-state extraction}\label{sec:spin state extraction}

The spin states $\langle S^x_i(t) \rangle$ are fit in a similar manner to Refs.~\cite{Marsh2025mcq} and~\cite{Marsh2026ham}, wherein this was performed for only one camera image per experimental shot. We extend this to the series of camera frames comprising a movie of one trajectory of the cavity emission per experimental shot. Using the same spatial heterodyne technique, we demodulate each camera frame to produce a time series of phase-resolved images. We fit the cavity center once per shot, on the highest signal frame, and use it to apply a fractional Fourier filter to reject noise inconsistent with the cavity field emission in its multimode configuration~\cite{Marsh2025mcq}. Each filtered image is then fit by least squares to extract the spin states $\langle \hat{S}_i^x\rangle(t)$, atomic gas widths $\sigma_{x/y}(t)$, and positions $\mbf{r}_i(t)$ for each spin and each frame of the trajectory. The sign of each continuous spin $\langle \hat{S}_i^x\rangle(t)$ determines the binarized spin state.

\subsubsection{Spin-flip detection}

Experimental noise can mimic spin flips for low amplitude spins. Thus, during spin flips, it can be challenging to distinguish between a spin that is rapidly fluctuating near zero amplitude and a spin that monotonically transits through zero amplitude. Low-passing the signal removes high-frequency temporal noise on the spin amplitude, at the cost of added uncertainty about the time at which the spin flipped. To address this, we employ a filtering and thresholding technique that strikes a balance between temporal resolution and event-detection fidelity.

Our filtering method employs a causal boxcar moving average, which depends on only the current and previous frames.  We use 7 frames, corresponding to 175~$\mu$s, for the data in the main text (which is taken with a 6-ms ramp time) as well as all other datasets in this supplement using 3~ms and 6~ms ramps. We use 5 frames, spanning 75~$\mu$s, for the 1-ms ramp data taken with 15-$\mu$s frame duration that is presented below. Our results are insensitive to the precise length of the filter kernel. We find that 7 frames is sufficient to smooth out fluctuations from least-squares fits and zero crossings while not obscuring fast-timescale dynamics.

\begin{figure*}[t!]
    \centering
    \includegraphics[width=0.7\linewidth]{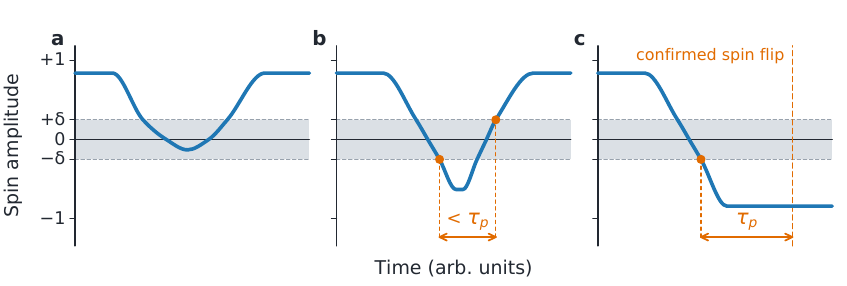}
    \caption{Illustration of the spin-flip detection criteria, using a deadband parameter $\delta$ and persistence time parameter $\tau_p$. a) The spin briefly enters the deadband, crosses zero, but then reverses and exits the deadband with the original sign, resulting in no spin-flip detection event. b) The spin exits the deadband with a new sign after crossing zero, but lingers with the new spin sign for less than the persistence time $\tau_p$ before recrossing zero and reverting to its original sign. This is not counted as a spin-flip event either. c) The spin crosses zero, exits the deadband and stays outside the deadband for a time $\geq\tau_p$. This is counted as a spin-flip event.}
    \label{SuppFig:SpinFlipDetection}
\end{figure*}

To determine the time at which a spin flip occurs, we employ ``deadband" and  ``persistence" criteria. The deadband refers to a two-sided band around zero spin amplitude, inside which we do not ascertain a spin's sign due to noise. While a spin is inside the deadband, it is treated as having the same sign as it had when it entered the deadband, and receives a new sign only when it exits the deadband. This spin may change sign or retain its original sign upon leaving the deadband. Persistence refers to the length of time required to establish the spin's sign, which we set to 275$~\mu \text{s}$, or 11 frames. Thus, we record a spin-flip event only when the spin fully crosses the deadband and maintains its new sign for the persistence time. These two parameters are graphically depicted in Fig.~\ref{SuppFig:SpinFlipDetection}. The flip is timestamped when the spin exits the deadband.

\subsubsection{Trajectory group identification}\label{sec:TGs}

We define trajectory groups (TGs) as sets of spin trajectories that share the same final spin state and which undergo the same set of spin flips, regardless of when those flips occur. Thus, trajectories with spins that flip multiple times, or two spins that flip in different order, can belong to the same TG. For example, the time-ordered set of spin flips $(2, 12, 2)$ (meaning spin 2 flipped, followed by spin 12, followed by spin 2 again) and $(12, 2)$ both reduce to the unordered spin flip sets \{2, 12\}. Thus, two spin trajectories having those spin flip sets would be grouped into the same TG. While this TG definition is less stringent than requiring the same flips in the same order, it is useful for capturing cases in which two spins flip at very similar times but in either order, or when a spin might hover around zero amplitude and flip multiple times.

To categorize trajectories into TGs, we first define a detection window during which spin flips are considered. The window starts at approximately 1~ms, when the spins' amplitudes have grown to the point where individual flips are easy to discern. The window ends before heating sets in, between 6 and 9.175~ms depending on the dataset (e.g., before 8.05~ms for $\mathbf{J}_1$). More precisely, the detection window ends when the estimated probability of fitting the correct sign for any site falls below 90\%, or the ramp ends, whichever is later. This uncertainty estimation is calculated by sampling noisy cavity fields stemming from known source distributions and comparing to the fit result. The final spin state is recorded as the binarized spin state after the last detected flip. Adjusting the start and end time of the detection window can sometimes create new, but small groups of 1--5 trajectories that are negligible compared to the primary TGs that can contain over one hundred trajectories.  Thus, the detection window choice does not significantly affect the overall group structure. 

\subsubsection{Spin rigidity calculation}

The algorithm for computing rigidity that is used in Fig.~\ref{fig:Fig4}, and described in the main text, yields a symmetric rigidity matrix $R_{ij}$. We compute a single rigidity measure for each spin by summing over the corresponding spin's column as $R_i = \sum_j R_{ij}$. Rigidity is time-dependent due to atomic gas motion:  When we group the spins into three rigidity categories, it is possible, but rare, that a spin will switch rigidity group membership during the trajectory. Nevertheless, accounting for this dynamical regrouping does not significantly affect the results presented in the main text, and we therefore use a time-independent rigidity measure that fixes a spin's rigidity group for each $\mathbf{J}$. The full procedure for assigning spins into rigidity groups is:
\begin{enumerate}
  \item Construct the dynamical connectivity matrix for each trajectory $\alpha$, yielding $J_{ij} ^\alpha (t)$.
  \item Average $J_{ij} ^ \alpha(t)$ over $t=0$ to 10~ms, resulting in a single time-averaged matrix per trajectory, $\overline{\mbf{J}}^\alpha$.
  \item Compute the rigidity matrix $R^\alpha$ associated with $\overline{\mbf{J}}^\alpha$ following the algorithm in Sec.~III of Ref.~\cite{Roma2013bso}. In brief, to compute the rigidity, we start by finding the binary ground state of $\overline{\mbf{J}}^\alpha$. Next, we iterate over the bonds of the network: for each bond $\overline{\mbf{J}}^\alpha _{ij}$, we flip the relative orientation of spins $i,j$ connected by the bond relative to their ground-state configuration. For example, if spins $i$ and $j$ are aligned in the ground state, we anti-align them. We then calculate the new ground state energy while keeping spins $i$ and $j$ fixed in the opposite configuration to the ground state. The rigidity $R^\alpha_{ij}$ is the difference in energies between the true ground state and the fixed-spin-pair ground state.
  \item Sum the columns of $R^\alpha$ to obtain an individual spin's rigidity for that trajectory, $R_i ^\alpha=\sum_j R_{ij}^\alpha$.
  \item Average $R_i ^\alpha$ over trajectories, resulting in a list of $N$ positive real numbers describing each spin's average rigidity for the given $\mathbf{J}$.
  \item Sort the list of rigidities and segment it into three groups. This determines the groups of spins with low, middle, and high rigidity.
\end{enumerate}
Using a rigidity matrix determined at early times for each replica (as opposed to taking a time average) yields results similar to Fig.~\ref{fig:Fig4}a. Thus, the rigidity groups are insensitive to the exact algorithm employed.

\subsubsection{Data visualization methods}
The dendrograms in Fig.~\ref{fig:Fig2} are computed using the hierarchical clustering algorithm with the average-linkage method \cite{Murtagh2011afh}. The leaf ordering is initially determined using the optimal leaf-ordering algorithm~\cite{Bar-Joseph2001fol}. This ordering is also used for the rows and columns of the overlap matrices in Figs.~\ref{fig:Fig2} and~\ref{fig:Fig4}. For visual continuity with previous frames in Fig.~\ref{fig:Fig2}, we then rearrange leaves in a manner that does not affect the hierarchical structure.

The trajectory flow plot in Fig.~\ref{fig:Fig2}a is generated using the Python package NetworkX~\cite{Hagberg2008ens}. Each observed binary spin state (up to $\mathbb{Z}_2$ symmetry) receives a unique vertical position on this plot. To determine these positions, we construct a graph $G=(V,E)$ whose vertices $V_i$ consist of all binary spin states $i$ belonging to the observed TGs in the detection window from approximately $t=1$~ms to about $t=8$~ms, as described in Sec.~\ref{sec:TGs}. The edges $E_{ij}$ connect vertices $i$ and $j$ in the graph. We weight $E_{ij}$ more heavily when we observe transitions between states $i$ and $j$ in adjacent frames, and when the overlap distance between the two states $d_{ij} = 1 - |q_{ij}|$ is small. The former weighting encourages configurations connected by observed spin flips to be close to each other, while the latter encourages configurations that are close in overlap distance to be near each other, even if they are not connected by flips. NetworkX then finds a 2D layout of $G$ that minimizes an energy function where the edge weights can be thought of as spring constants binding nodes together. That is, NetworkX assigns each vertex an $(x,y)$ coordinate in space. Finally, we project this 2D layout onto a 1D layout using the first principal component of the matrix of vertex coordinates. This determines the vertical ordering of spin configurations in the trajectory flow plots. We perform a similar process to determine the positions of spin configurations outside the detection window, while holding the positions inside the detection window fixed, to connect early and late times. The parameters for the trajectory flow plot, including those for edge-weighting functions~\cite{Manning2008iti}, are chosen to yield a clear qualitative visualization of TG dynamics. They do not affect any quantitative analyses of our results.

Each individual trajectory (replica) is plotted as a function of time in the trajectory flow plot, sampled at 0.5-ms intervals for visual clarity. A single connected line representing each trajectory moves up or down on the vertical axis between times if any spins flip. We color the trajectories according to their TG membership for TGs with ${\geq}4$ members. Multiple replicas with the same spin configuration at a given time are indicated with thicker lines.

In the main text, we remarked that the most populated TG for $\mbf{J}_1$, TG1, does not evolve toward a local minimum much after the initial organization due to the pinning of spin 9 by its own self-interaction; see Fig.~\ref{fig:Fig2}b.  That is, the Hamiltonian contains a self-interaction term of the form $- J_{ii} (\hat{S}_x ^{i})^2$ that is minimized with increasing spin amplitude, regardless of the spin's couplings, because $J_{ii} > 0$. Consequently, although a spin may lower its energy by undergoing a spin flip to align to the local field produced by the other spins, $\sum_{j \neq i} J_{ij} \hat{S}^j_x$, there may be an energy barrier from the self-energy that prevents it from doing so. At very early times, spin 9 aligns with the local field generated by the other spins.  However, as those spins grow in amplitude, the sign of the local field at spin 9's location reverses. By this time, spin 9 has itself gained sufficient amplitude such that its self-interaction prevents flipping until heating ensues.

\subsubsection{Entropy calculation}
We use the Shannon entropy to quantify the number of distinct spin configurations observed over time. To calculate this, we first compute the empirical probability distribution over binary spin states $\mbf{s}=(\pm1,\cdots,\pm1)$ at each time:
\begin{equation}
    \label{eq:sample_prob_dist}
    p(\mathbf{s}, t) =
    \frac{1}{N_{\mathrm{shots}}}
    \sum_{\alpha=1}^{N_{\mathrm{shots}}}
    \begin{cases}
    1, & \operatorname{sgn}[\langle\mathbf{S^{x,\alpha}}\rangle(t)] = \mathbf{s}, \\
    0, & \operatorname{sgn}[\langle\mathbf{S^{x,\alpha}}\rangle(t)] \ne \mathbf{s},
    \end{cases}
\end{equation}
where $N_\mathrm{shots}$ is the number of experimental shots, and the sign function is applied elementwise to the measured spin values $\langle\mathbf{S^{x,\alpha}}\rangle(t)=[\langle\hat{S}_1^{x,\alpha}\rangle(t),\cdots,\langle\hat{S}_N^{x,\alpha}\rangle(t)]$ for each trajectory $\alpha$.
Then, the base-2 Shannon entropy at each time is
\begin{equation}
    \label{eq:entropy}
    H(t) = -\sum_{\mathbf{s} } p(\mathbf{s}, t) \log_2 p(\mathbf{s}, t).
\end{equation}
After accounting for $\mathbb{Z}_2$ symmetry, the maximal entropy is $N - 1$ and the minimal entropy is 0. The entropy computed over the sample probability distribution is known to be biased~\cite{Zahl1977jai}.  At early times in ramp sequence, the spins are in a paramagnetic phase where one would expect to sample a uniformly random configuration distribution and estimate the entropy as $N-1$. However, with only ${\sim} 300 \ll 2^{14}$ experimental shots, the estimated value in Fig.~\ref{fig:Fig1}e is less than $N-1$. Thus, the paramagnetic reference lines are computed by considering a sample size equal to the number of trajectories, yielding a comparison point for the data.

\subsubsection{Ultrametricity $K$-correlator}\label{sec: K-corr}

The $K$-correlator~\cite{Katzgraber2009uac} quantifies the degree to which a set of spin configurations satisfies the strong triangle inequality, forming an ultrametric space. Computing the $K$-correlator involves sampling triples of spin states and quantifying the degree to which the strong triangle inequality is violated, normalized by the standard deviation of overlap distances $d_{\alpha\beta}=1-|q_{\alpha\beta}|$~\cite{Katzgraber2009uac}. At each time, we draw up to 10,000 randomly sampled triples of replicas $\mathbf{S^{x,\alpha}}(t)$ from our data (without replacement; we use all triples if there are fewer than 10,000). Triples that have a pair of sign-matching configurations are discarded to avoid biasing the metric towards lower values with trivially ultrametric distributions.  We continue sampling until 10,000 valid triples have been collected. Each triple of states is sorted by overlap distance, from which we compute  $(d_{\text{max}} - d_{\text{med}})/\rho(d)$, where $d_\mathrm{max}$ is the maximum of the three distances, $d_\mathrm{med}$ is the median distance, and $\rho(d)$ is the standard deviation of the distribution of all sampled overlap distances at that time. The mean $K$-correlator, which we denote $\langle K \rangle$, is order one in the paramagnet phase and drops when there is ultrametric order, with zero corresponding to a perfectly ultrametric space. For the horizontal reference line in Fig.~\ref{fig:Fig3}d, corresponding to a paramagnetic phase, we sample normalized spin states from a uniform random distribution and compute their $K$-correlator distribution and mean $\langle K \rangle$. The number of samples for the paramagnetic reference matches the number of experimental replicas.

\begin{figure*}[t!]
    \centering
    \includegraphics[width=\linewidth]{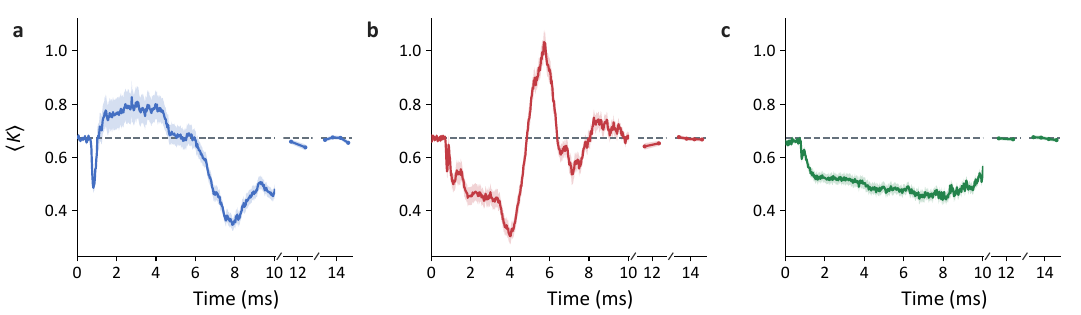}
   \caption{Panels a, b, and c are the $K$-correlator for the three disorder realizations $\mathbf{J}_1$, $\mathbf{J}_2$, and $\mathbf{J}_3$, respectively; panel c is a reproduction of Fig.~\ref{fig:Fig3}d. Plotted is the mean value of the $K$-correlator over triples of replicas in three different spin configurations versus time. The paramagnetic reference value (for the same number of observed replicas) is shown in a gray dashed line. Shading around each $\langle K \rangle$ line indicates measurement uncertainty and is calculated from bootstrap error estimation. }
    \label{SuppFig:AllJsKCorr}
\end{figure*}

Figure~\ref{SuppFig:AllJsKCorr} shows $\langle K \rangle$ for all three disorder realizations. In $\mathbf{J}_3$, the replicas occupy many configurations (Fig.~\ref{fig:Fig1}e), so $\langle K \rangle$ averages over many different triples of configurations, yielding an estimate of $\langle K\rangle$. By contrast, in $\mathbf{J}_1$ and $\mathbf{J}_2$, once the spins have organized, most replicas occupy only two or three spin configurations (i.e., there are only a few TGs). The value of $\langle K \rangle$ is determined by the overlaps among just these few configurations. Consequently, a single spin flip in one TG can substantially change $\langle K \rangle$, yielding large fluctuations in $\langle K \rangle$ over time for $\mbf{J}_1$ and $\mbf{J}_2$. These fluctuations render the $K$-correlator an inappropriate metric for quantifying ultrametricity for these $\mathbf{J}$ matrices. 

We now examine ultrametricity for $\mathbf{J}_1$ and $\mathbf{J}_2$ using the configuration separations between TGs, defined as the number of spins whose signs differ between two TGs. After 1.3~ms of evolution for $\mathbf{J}_1$, the joint purple/green group (TG2/4) in Fig.~\ref{fig:Fig2} is two flips from the blue TG (TG1) and four from the red TG (TG3). The blue and red TGs are six flips apart. An ultrametric triple must have the two largest separations be equal, while in this case they are six and four flips, so $\langle K \rangle$ lies above the paramagnetic reference value from about $t=1.0$ to 6.0~ms; see Fig.~\ref{SuppFig:AllJsKCorr}a. However, by 7.1~ms, further flips bring the purple and red TGs to within one flip of each other, and the separations between TGs become four, one, and five flips. The two largest separations then differ by only one flip instead of two, and $\langle K \rangle$ falls below the paramagnetic reference. Thus, we observe that after initially ordering into a nascent ultrametric space soon after the hierarchy is established, spin-flip dynamics transiently violate the strong triangle inequality to reach a deeper ultrametric hierarchy than at early times. 

\begin{figure*}[t!]
    \centering
    \includegraphics[width=1.0\linewidth]{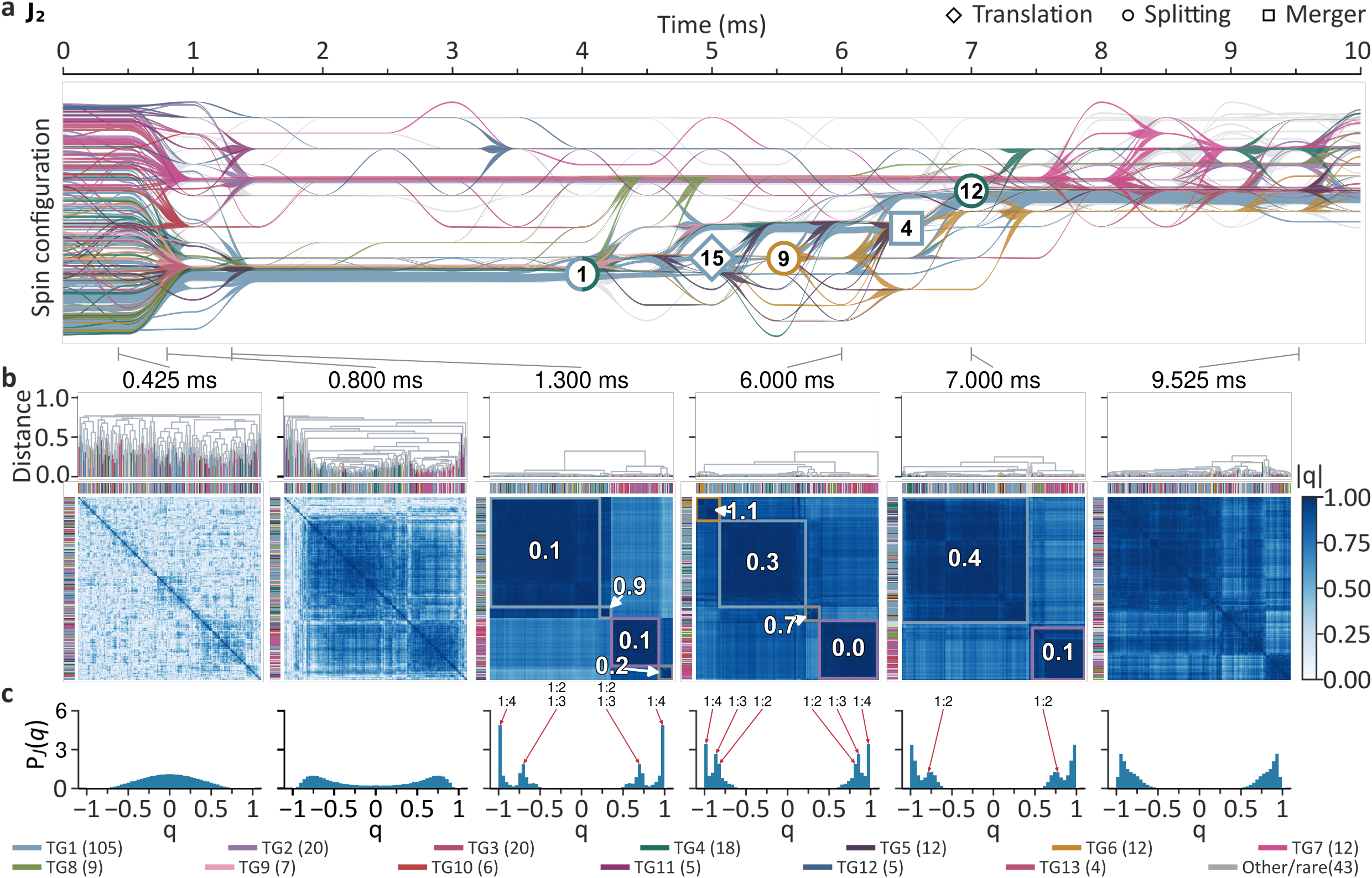}
    \caption{Temporal flow of hierarchical organization for $\mathbf{J}_2$ with $N=15$. a) Trajectory flow plot. Each color corresponds to a distinct TG. The symbols indicate when branching dynamics occur and which spin drives the dynamics. b) The time-resolved overlap matrix $q_{\alpha \beta}(t)$ and dendrogram produced through hierarchical clustering. Colors indicate TG membership. Well-populated TGs are annotated in the overlap matrix with their average distance to a local minimum of the energy landscape. c) The dynamical spin overlap distribution $P_J(q)$ at the times selected in (b). Arrows indicate which TG groups together produce the peaks indicated in the overlap distribution.}
    \label{SuppFig:J2}
\end{figure*}

The transient peak in $\langle K \rangle$ for $\mbf{J}_2$ around 5-6~ms can be understood as follows. From $t=1.3$~ms until about 4~ms, most replicas belong to one of only two spin configurations that are three flips apart; see the blue and pink lines in Fig.~\ref{SuppFig:J2}. Since every triple that enters $\langle K \rangle$ is required to contain three distinct configurations, $\langle K \rangle$ becomes sensitive to the few replicas outside these two dominant spin configurations. From $t=4$ to $6.5$~ms, one of the dominant spin configurations (the blue line) undergoes a branching process. We can see that the orange TG (TG6) moves to new sub-block in the overlap matrix around $6$~ms. After this branching occurs, $\langle K \rangle$ is strongly influenced by these three spin configurations (those belonging to the pink, blue, and orange TGs). The separations between them are one, one, and two flips, not satisfying the strong triangle inequality, and yielding a $\langle K\rangle$ above the paramagnetic reference. Between $7$ and $8$~ms, further late-time flips (e.g., from TG4) continue to reorganize the overlap matrix. The block structure becomes less pronounced as the system begins to heat, and $\langle K \rangle$ moves back toward the paramagnetic reference value. In summary, the small number of spin configurations for $\mbf{J}_2$ makes $\langle K \rangle$ more sensitive to ultrametric violations as TGs undergo flips.

\subsection{Trajectory visualizations for $\mathbf{J}_2$ and $\mathbf{J}_3$}

\begin{figure*}[t!]
    \centering
    \includegraphics[width=1.0\linewidth]{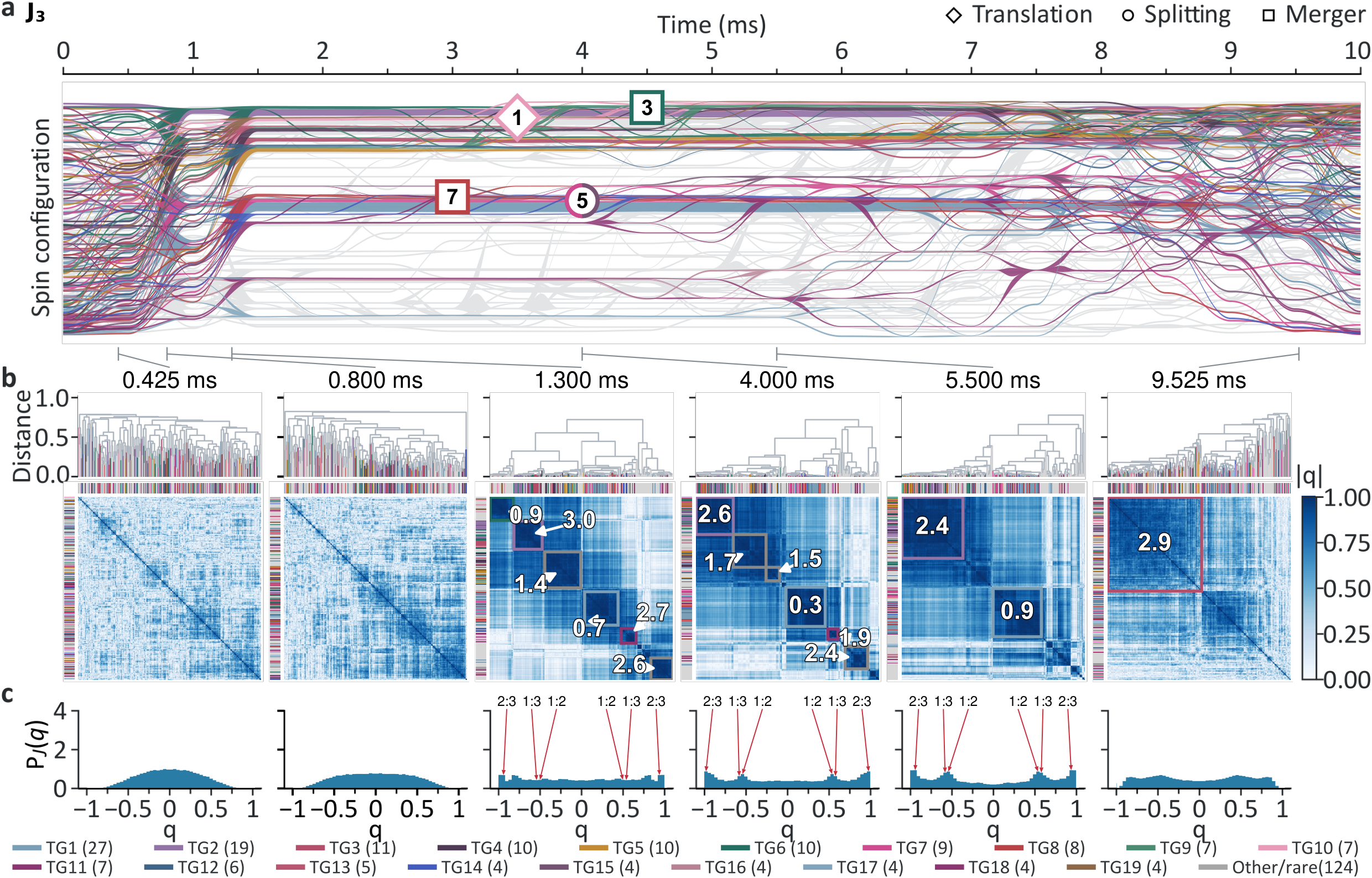}
    \caption{Temporal flow of hierarchical organization for $\mathbf{J}_3$ with $N=15$, similar to Fig.~\ref{fig:Fig2} and Fig.~\ref{SuppFig:J2}. a) Trajectory flow plot. b) Time-resolved overlap matrices and dendrograms from hierarchical clustering, with distances to local energy minima annotated. c) Dynamical spin-overlap distributions, with identifiable peaks annotated according to the TGs that produce the peak.}
    \label{SuppFig:J3}
\end{figure*}

We present trajectory visualizations for $\mathbf{J}_2$ and $\mathbf{J}_3$ in Figs.~\ref{SuppFig:J2}~and~\ref{SuppFig:J3} following the same format as Fig.~\ref{fig:Fig2}. The behavior observed for this $\mathbf{J}$ is qualitatively similar to that of $\mathbf{J}_1$. $\mathbf{J}_2$ concentrates most of its trajectories into a few TGs. Most of the trajectories experience a small number of spin-flip events that guide the different TGs closer to their respective local minima. Strong peaks at $q=\pm1$ are observed in the 1D overlap distribution, indicating a deeply ordered phase, although there is considerably less support in the interior of the overlap distribution, due to the small spin-flip distances between the TGs.

The trajectory visualization for $\mathbf{J}_3$ is shown in Fig.~\ref{SuppFig:J3}. Its higher entropy is apparent, as also exhibited in Fig.~\ref{fig:Fig1}e, in the fact that many more distinct spin configurations are found. The trajectories organize more broadly across TGs and have fewer common spin-flip events per TG. These results are consistent with an energy spectrum with smaller gaps, which we compute numerically for each $\mathbf{J}$ in Fig.~\ref{fig:EnergySpectra}. Smaller gaps in $\mbf{J}_3$ are expected to lead to the population of a greater number of excited states. Furthermore, the $P(q)$ have strong support across the full range of $q$, indicating large spin-flip distances between the many TGs, as expected in a spin glass with replica symmetry breaking~\cite{Kroeze2025dor,Marsh2025mcq}.

\subsection{Numerical simulations}\label{sec:sims}

We simulate replicas of the cavity QED spin glass using a mean-field model of the spin dynamics to compare with the experimental data. The simulations show discrepancies with the measured data at the quantitative level, as expected for our simplified model. However, they capture that spins can flip past threshold, an essential aspect of the measured dynamics, and they exhibit qualitative similarities to the measured data.

To perform mean-field trajectory simulations, we use the semiclassical equations of motion that describe a homodyne unraveling of the master equation in the limit of quantum state diffusion, treating our system as evolving under continuous weak measurement as described in Sec.~\ref{sec:theory}. To obtain the equations of motion, we evaluate Eq.~\eqref{eq:EOM} for each spin operator $\hat{S}_i^{x/y/z}$ and then perform a mean-field approximation by factorizing expectation values of products of observables. See Eqs.~E2--E4 of Ref.~\cite{Marsh2024ear} for the full set of mean-field equations. To improve the agreement between the simulations and the experimental data, we incorporate variations in atom number and gas positions similar to those occurring in the experiment. Specifically, we model atom-number fluctuations at the 10\% level between trajectories and sites, and $\sim$0.5$~\mu$m variations in the initial COM position of the array of atomic gases. We also include the overdamped model of atomic motion discussed in~\cite{Marsh2026ham} as an approximate description of polaronic effects to the $\mathbf{J}$ matrix. We simulate 400 mean-field trajectories for each of the three $\mathbf{J}$ matrices presented in the main text. For each trajectory, we initialize the collective spin in the normal state $(S^x_i, S^y_i, S^z_i) = (0, 0, -S)$, where $S=N_A/2$ is the total spin, before ramping the transverse pump $\Omega_p^2$ to 8$\times$ the threshold value over 6~ms, as in the experiment. We use the measured atom number and gas sizes to set $S$ for each collective spin and use the average fitted gas sizes and experimentally programmed positions to calculate the initial $\mathbf{J}$ matrix.

\begin{figure*}[t!]
    \centering
    \includegraphics[width=1.0\linewidth]{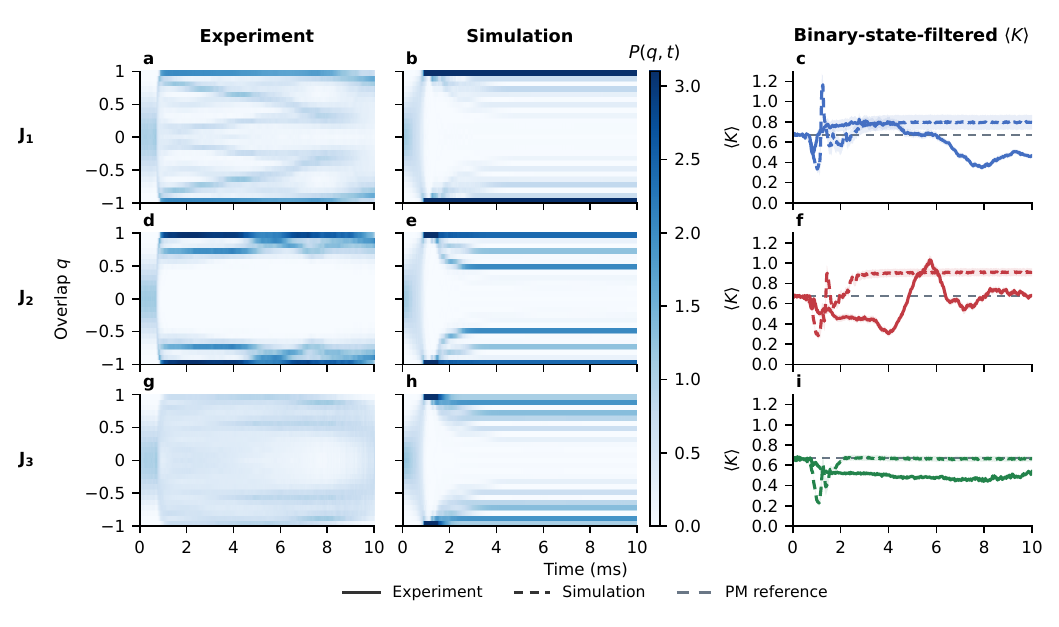}
    \caption{Comparison of the experimental results to mean-field trajectory simulations. Rows show $\mathbf{J}_1$, $\mathbf{J}_2$, and $\mathbf{J}_3$, respectively. Panels a,~d,~and~g show the experimental overlap distributions $P(q,t)$ from Fig.~\ref{fig:Fig3}a--c. Panels b,~e,~and~h show the corresponding simulations. Panels c,~f,~and~i compare the binary-state-filtered $\langle K \rangle(t)$ for the experimental data (solid) and the simulation (dashed), with the value of the random reference shown in gray.}
    \label{SuppFig:meanfield}
\end{figure*}

Figure~\ref{SuppFig:meanfield} compares the experimental overlap distributions $P(q,t)$ and the $\langle K\rangle(t)$ to that found from the mean-field trajectory simulations. The mean-field model reproduces both the early-time overlap distribution centered at $q=0$ and the emergence of an ordered phase characterized by peaks at $q=\pm1$ upon traversing the superradiant phase transition. The mean-field simulations also reproduce the emergence of interior peaks in the overlap distribution. The precise location, weight, and spread of those peaks do not quantitatively match the experimentally observed distributions, as discussed below. The mean-field simulations only partially reproduce the experimentally observed behavior in the $K$-correlator. The simulations again match the experimental data before threshold and exhibit a similar dip in $\langle K \rangle$ soon after threshold. However, the simulated $\langle K \rangle$ differs from the data following threshold.  The experimental $\langle K \rangle$ evolve as a consequence of the spin dynamics discussed in Sec.~\ref{sec: K-corr}, whereas the simulated $\langle K \rangle$ become static around 3~ms. Despite this significant difference, the mean-field simulations capture how $\langle K\rangle$ can exceed the paramagnetic level.

Achieving quantitative agreement between the mean-field simulations and the experimental data is challenging for a number of reasons. Critical fluctuations that occur while traversing the spin-glass transition may affect the spin-state distribution found after the ramp. These fluctuations are not well-captured at the level of mean-field theory~\cite{Hosseinabadi2024ffe}. That is, the mean-field approximation neglects higher-order fluctuations and entanglement near threshold, effects that might play an important role in accurately describing the spin dynamics. Imperfect mode degeneracy~\cite{Vaidya2018tpa} may also limit the accuracy of our simulated $\mbf{J}$ matrices~\cite{Kroeze2025dor}. Finally, fully capturing all the experimental effects requires simulating the motional dynamics of the atomic field, which goes far beyond the simple Gaussian model described in Sec.~\ref{sec:theory}. While these effects limit the accuracy of our simulations, they have no bearing on the experimental results and the conclusions drawn from them.

\subsection{Additional data}
The main text presents data for three different $\mathbf{J}$ disorder realizations, each with $N = 15$ spins and a linear transverse pump ramp over 6~ms to 8$\times$ the superradiant threshold power. Here, we present studies of the effects of changing the ramp rate and system size.   

\subsubsection{Ramp rate scan}
For each of the three $N = 15$ $\mathbf{J}$ matrices in the main text, we now present additional data for the situation where we ramp the transverse pump to the same final power $8\times$ above the superradiant threshold but use a ramp over a shorter duration, either 3~ms or 1~ms instead of 6~ms.  We record $\sim$300 experimental trajectories for the different ramp rates, similar to the number used in the main text. Several qualitative and quantitative trends persist across all three ramp rates. However, as we discuss below, the ramp rate does seem to affect the dynamics of trajectory groups.

\begin{figure}
    \centering
    \includegraphics[width=\linewidth]{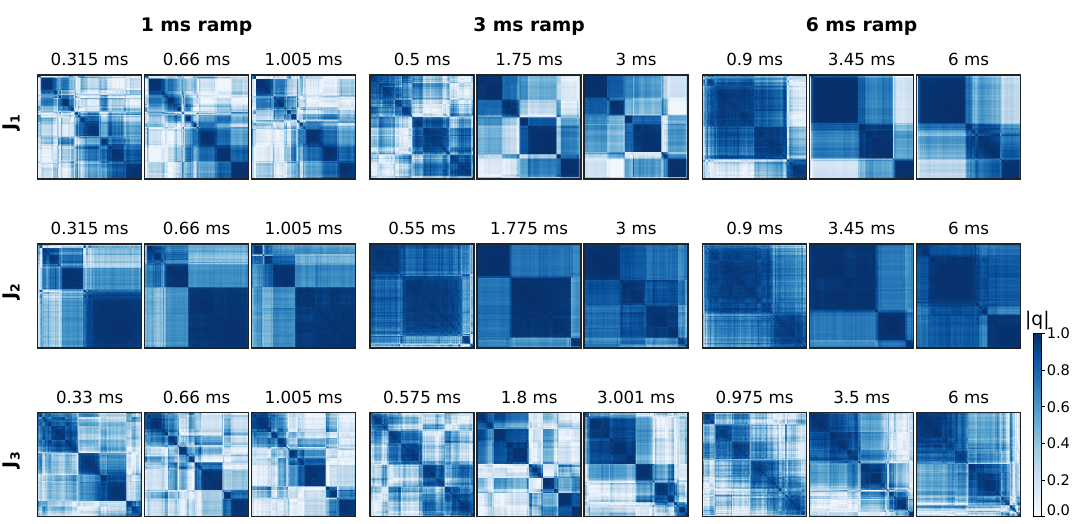}
    \caption{Overlap matrices as a function of ramp rate. Each row shows overlap matrices for $\mathbf{J}_1$, $\mathbf{J}_2$, and $\mathbf{J}_3$. $\mathbf{J}_1$ was presented in the main text for the 6-ms ramp. The three column blocks display data taken with 1, 3, and 6-ms ramp rates. The three sub-columns show overlap matrices at three different moments in time: at the end of the initial organization, near the middle of the ramp, and at the end of the ramp.}
    \label{fig:OlapRampRate}
\end{figure}

In Fig.~\ref{fig:OlapRampRate}, we show overlap matrices at a few different times for the three ramp rates for each $\mathbf{J}$ matrix. Across ramp rates, we observe the overlap matrices to become more complex and noisy soon after threshold, in addition to seeing blocks of the overlap matrix coalescing or dividing as time goes on. However, faster ramp rates tend to yield a richer structure and more unique spin configurations, a result which we have observed signatures of in a previous work~\cite{Marsh2025mcq}, and which is consistent with Landau-Zener-like dynamics.

\begin{figure}
    \centering
    \includegraphics[width=0.85\linewidth]{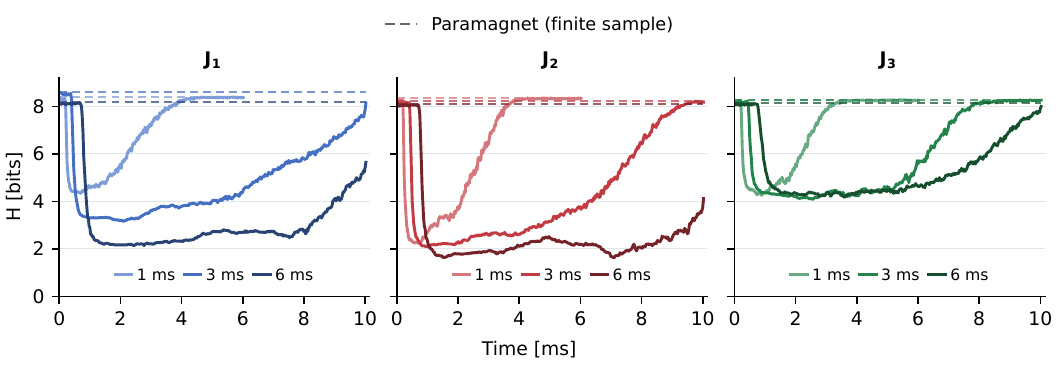}
    \caption{Base-2 Shannon entropy of the binary spin configuration distribution as a function of time for 1, 3, and 6-ms ramp rates for the $N = 15$ $\mathbf{J}$ coupling matrices. Horizontal dashed lines show the expected value of the entropy given a uniform random sample of the number of observed shots.}
    \label{fig:RampRateEntropy}
\end{figure}

We quantify the diversity in the spin configuration distribution through the base-2 Shannon entropy.  We plot the entropy as a function of time in Fig.~\ref{fig:RampRateEntropy}. While the entropy is generally higher for faster ramp rates, the particular structure and dynamics associated with each $\mathbf{J}$ means that the entropy minimum occurs at different moments in time. 

\begin{figure}
    \centering
    \includegraphics[width=0.85\linewidth]{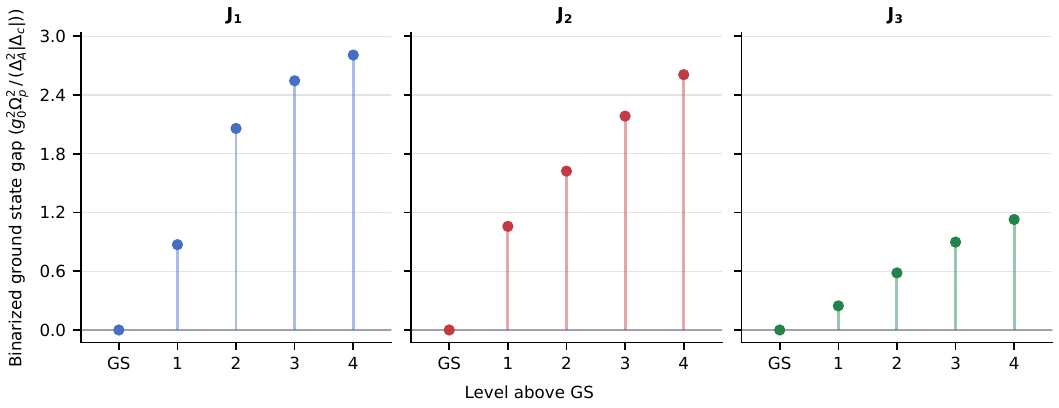}
    \caption{Energy spectra of the binarized Ising energy, relative to the ground state, of the first 5 local minima for the three $\mathbf{J}$ matrices. For each $\mathbf{J}(t)$, we compute the energies of its local minima relative to the ground state. We then average these gaps over trajectories and times from $t=0$ to the start of the TG detection window (i.e., the onset of organization).}
    \label{fig:EnergySpectra}
\end{figure}

The higher entropy for $\mathbf{J}_3$ across ramp rates, compared to $\mathbf{J}_1$ or $\mathbf{J}_2$, is consistent with a smaller spectral energy gap in this coupling matrix. The energy spectra of the binarized Ising energy $-\sum_{ij}J_{ij} s_i s_j$ for the $\mathbf{J}$ are shown in Fig.~\ref{fig:EnergySpectra}, and indeed we see that $\mathbf{J}_3$ has many states near the ground state.

The $K$-correlator is shown for the different ramp rates in Fig.~\ref{fig:RampRateK}. As we remarked in the main text and earlier in the supplement, when an ensemble finds very few spin configurations, the $K$-correlator test can be inconclusive; in fact, it can rise above the paramagnetic value. A faster ramp rate tends to yield higher-entropy distributions, for which the $K$-correlator is better behaved, and thus $\langle K \rangle$ typically stays below the paramagnetic level for the faster ramp rates. Structural similarities across ramp rates are apparent, especially for the two slower ramp rates. For example, in the main text, we remarked that the bump in the $K$-correlator for $\mathbf{J}_1$ occurred due to a common pattern of spin flips within one trajectory group reducing the number of unique triples of spin states. A similar bump is visible for the 3~ms ramp, and indeed, it is the same pattern of spin flips that occurs. On the other hand, the $K$-correlator for $\mathbf{J}_1$ with the 1-ms ramp has a less dramatic bump. The 1-ms data does organize into the same initial spin configuration, but the same subsequent spin flips tend to occur later in the ramp (i.e., at higher pump power), if at all. This might be because the slower ramps have smaller $S^x$ amplitudes compared to faster ramps \textit{at the same $\Omega_p^2/\Omega_t^2$}. This can occur through mechanisms such as spontaneous emission-induced atom loss, whose cumulative effect is greater for the slower ramps. When a spin has higher $S^x$ amplitude, the self-reinforcing interaction ${S^x_i}^2 J_{ii}$ more strongly opposes a flip.
\begin{figure}
    \centering
    \includegraphics[width=0.85\linewidth]{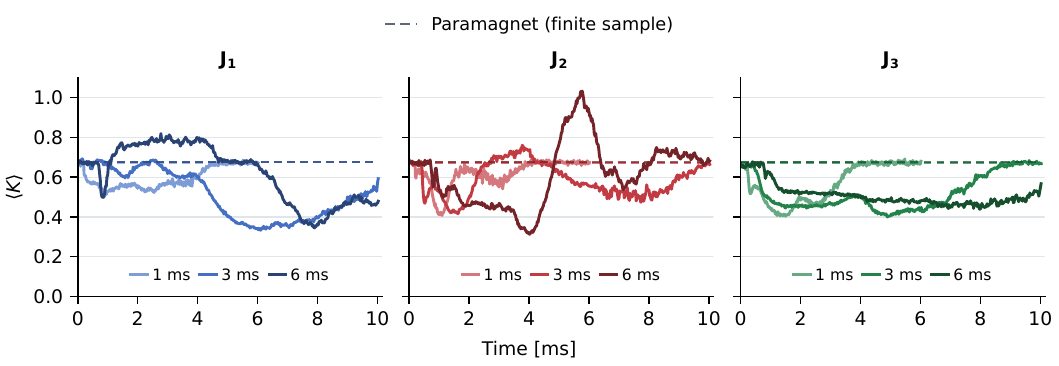}
    \caption{$K$-correlator as a function of time for 1, 3, and 6-ms ramps. Each plot has three lines, one for each of the three ramp rates.}
    \label{fig:RampRateK}
\end{figure}

\subsubsection{System size scan}

\begin{figure}[t!]
    \centering
    \includegraphics[width=\linewidth]{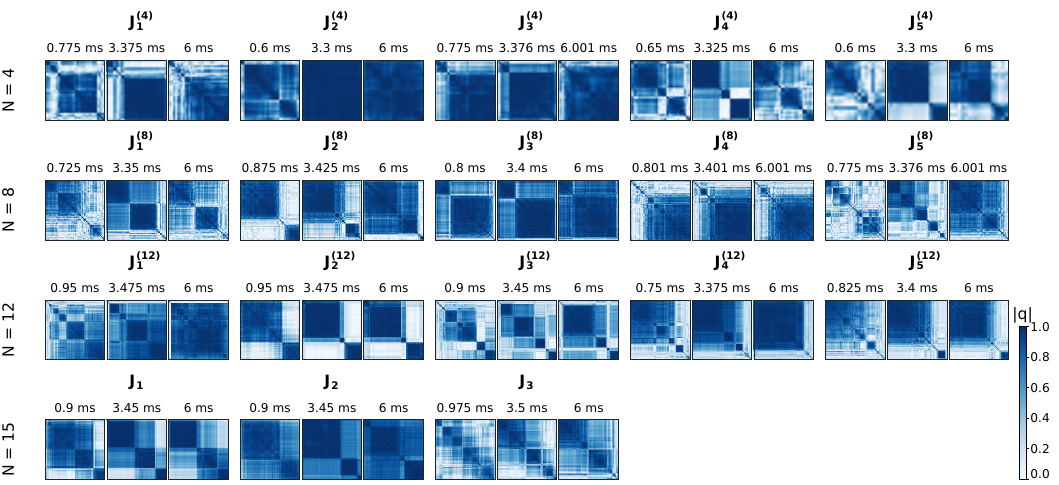}
    \caption{Overlap matrices for the four system sizes studied, $N=15$, $N = 12$, $N = 8$, and $N = 4$.}
    \label{fig:FiniteSizeOlap}
\end{figure}

\begin{figure}[h!]
    \centering
    \includegraphics[width=0.85\linewidth]{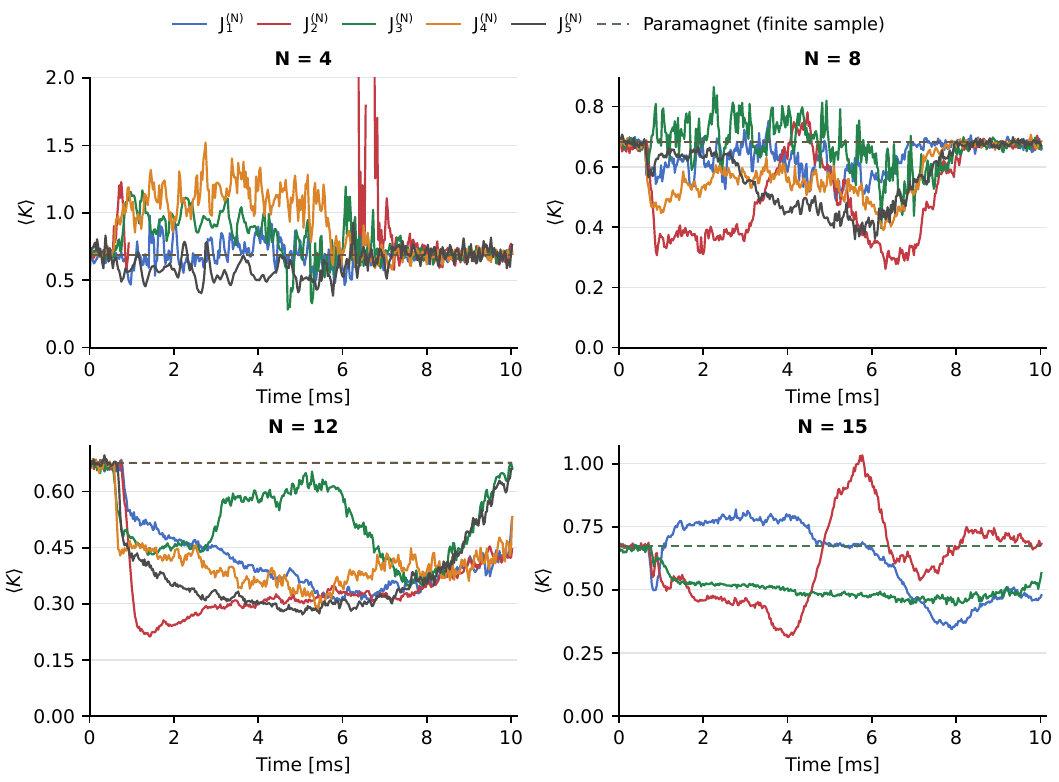}
    \caption{$K$-correlator as a function of time for $N = $ 4, 8, 12, and 15. Each plot has multiple curves, one for each $\mathbf{J}$. The $y$-axis for $N=4$ has been clipped at 2.0 for visual clarity. The $K$-correlator for $N = 15$, $\mathbf{J}_3$ is presented in the main text.}
    \label{fig:FiniteSizeK}
\end{figure}

We now turn to the effect of varying the number of spins in the network. We show five $\mathbf{J}$ matrices for each of the system sizes $N = 12$, $N = 8$, and $N = 4$, all with 6-ms ramps to 8$\times$ the superradiant threshold.  At smaller $N$, the overlap distributions exhibit less structure due to the inherently smaller dimensionality of the energy landscape.  This makes it adequate to reduce the number of trajectories recorded from $\sim 300$ for $N=15$ to $\sim 200$ for $N = 12$, $\sim 100$ for $N = 8$, and $\sim 20$ for $N = 4$. In Fig.~ \ref{fig:FiniteSizeOlap}, we show overlap matrices at three different times---just after the initial organization, in the middle of the ramp, and at the end of the ramp. Note that at $N = 4$, the degree of frustration is significantly reduced (at least three spins are required for a frustrated triangle), and as a result, we often find the same spin state for $\mathbf{J}_2$. Additionally, we adjust our optical evaporation sequence to roughly hold the atom number per site constant; as a consequence, heating begins sooner for the smaller system sizes with fewer overall atoms. As such, overlap matrices appear slightly noisier at the end of the ramp for $N = 4$ and $N = 8$. Overall, we observe consistent phenomena across different $N$: The overlap matrix is a bit more entropic and noisy soon after the initial organization, and then blocks of matrix coalesce or divide as time goes on. The $\mathbf{J}$ matrices vary in the number of TGs the dynamics produce, with some possessing only a few, while others exhibit many.

The system-size scan allows us to investigate how the dynamics of the $K$-correlator seem to be qualitatively $\mathbf{J}$-dependent, even as ensemble sizes shrink; see Fig.~\ref{fig:FiniteSizeK}. $\mathbf{J}$ matrices that produce more complex overlap distributions with lots of spin flips tend to develop bumps in the $K$-correlator because spin flips cause temporary violations of ultrametricity. Good examples of this effect are $N = 15$ $\mathbf{J}_1$ (described in the main text), $N = 12$ $\mathbf{J}_3$, and $N = 8$ $\mathbf{J}_2$. Referring back to the galleries of overlap matrices in Fig.~\ref{fig:FiniteSizeOlap}, these three $\mathbf{J}$s all show significant reorganization between panels. $\mathbf{J}_1$ in the main text has a common spin-flip event that changes the value of a large off-diagonal block. $N = 12$ $\mathbf{J}_3$ shows the bottom two large blocks coalescing between the middle and end of the ramp, corresponding to the bump around 3--5~ms in the $K$-correlator. Likewise, $N = 8$ $\mathbf{J}_2$ begins with a dip in the $K$-correlator, rising around 3 ms as spins start to flip after the initial organization. It plateaus between 3--5~ms and then decreases again as the spins in the upper left block finish flipping, and end nearer to the lower right block. Note again that datasets which are low-entropy, such as those at $N = 4$ or $N = 8$ $\mathbf{J}_1$  also display $\langle K \rangle$ values that at times exceed the paramagnetic limit, simply because there are very few states to sample. ($N=12$ $\mathbf{J}_4$ has one large block, but also has a significant collection of rare states in the upper left.) For $N=4$, there are gaps in the $\mathbf{J}_2$ curve where there are less than 3 distinct binary states.

\subsection{Time-resolved magnetization distributions}

\begin{figure}
    \centering
    \includegraphics[width=\linewidth]{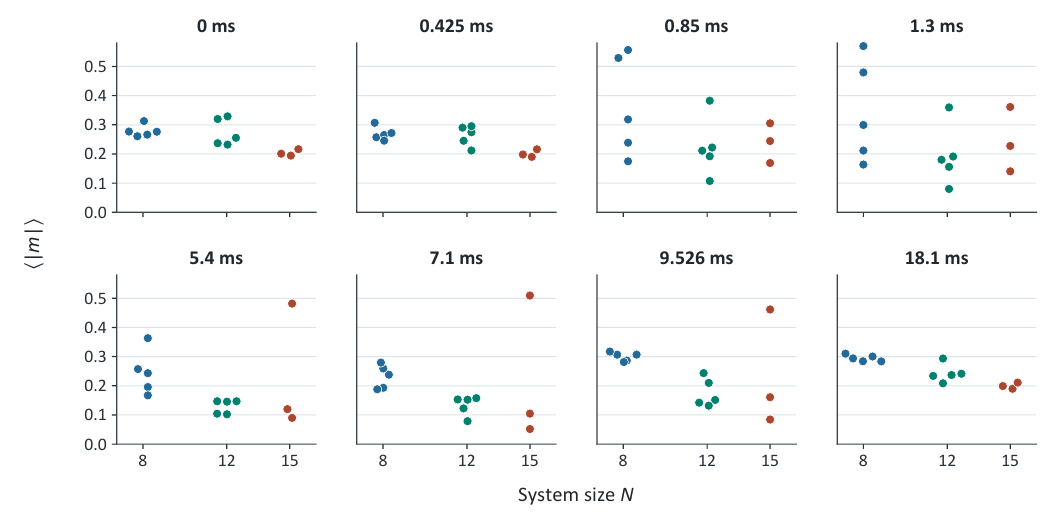}
   \caption{Time-resolved $\langle |m| \rangle$ for a range of system sizes for all $\mathbf{J}$ studied. The mean absolute magnetization    generally decreases with increasing system size, providing evidence for spin glass order.}
    \label{SuppFig:AllJsMagnetization}
\end{figure}

Our previous study~\cite{Marsh2025mcq} extracted the distribution of the magnetization order parameter $m=\sum_i^N\ex{\hat{S}_i^x}/N$ only once after organization. Over a range of system sizes, the results were consistent with spin-glass order: a decreasing mean of the absolute-valued magnetization with increasing system size. We find consistent results in our current time-resolved measurements as well, shown in Fig.~\ref{SuppFig:AllJsMagnetization}. We calculate this distribution from normalized spins to focus on the relative orientation of the spin ensembles while disregarding their overall amplitude. Due to the finite size of the systems studied, we notice large variability between $\mathbf{J}$ matrices. This large variability can be understood from the contribution of individual peaks in the magnetization distribution produced by particular TGs. 

\begin{figure}
    \centering
    \includegraphics[width=\linewidth]{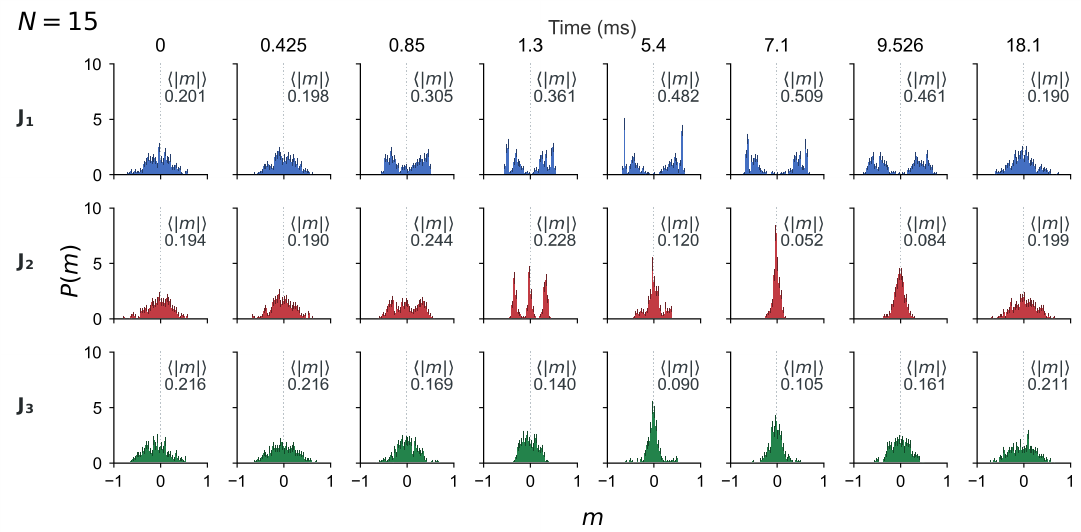}
   \caption{Magnetization distributions at select times for the three $N=15$ disorder realizations. Error bars on each bin show $\pm 1$ standard error.}
    \label{SuppFig:N15Magnetization}
\end{figure}

The full time-resolved magnetization distribution for $N=15$ is shown in Fig.~\ref{SuppFig:N15Magnetization}. Disorder realizations $\mathbf{J}_1$ and $\mathbf{J}_2$ have distinct peaks in magnetization in the ordered phase, owing to the few states that a majority of replicas find. On the other hand, due to the richer spectrum of $\mathbf{J}_3$, a more continuous magnetization distribution is found. Our microscopic spin resolution allows us to track peak locations in the magnetization distributions directly from the extracted spin configurations. For example, for the distributions where individual peaks are found in the $N=15$ $\mathbf{J}_2$  distribution at 1.3~ms, we can identify the peaks at $m \approx 1/3$ as predominantly coming from its TG1, while the peak near 0 is from TG2 and TG3.

\renewcommand{\theequation}{S\arabic{equation}}
\renewcommand{\thefigure}{S\arabic{figure}}
\setcounter{figure}{0}
\setcounter{equation}{0} 
\setcounter{figure}{0}
\setcounter{equation}{0} 


\begin{thebibliography}{62}%
\makeatletter
\providecommand \@ifxundefined [1]{%
 \@ifx{#1\undefined}
}%
\providecommand \@ifnum [1]{%
 \ifnum #1\expandafter \@firstoftwo
 \else \expandafter \@secondoftwo
 \fi
}%
\providecommand \@ifx [1]{%
 \ifx #1\expandafter \@firstoftwo
 \else \expandafter \@secondoftwo
 \fi
}%
\providecommand \natexlab [1]{#1}%
\providecommand \enquote  [1]{``#1''}%
\providecommand \bibnamefont  [1]{#1}%
\providecommand \bibfnamefont [1]{#1}%
\providecommand \citenamefont [1]{#1}%
\providecommand \href@noop [0]{\@secondoftwo}%
\providecommand \href [0]{\begingroup \@sanitize@url \@href}%
\providecommand \@href[1]{\@@startlink{#1}\@@href}%
\providecommand \@@href[1]{\endgroup#1\@@endlink}%
\providecommand \@sanitize@url [0]{\catcode `\\12\catcode `\$12\catcode `\&12\catcode `\#12\catcode `\^12\catcode `\_12\catcode `\%12\relax}%
\providecommand \@@startlink[1]{}%
\providecommand \@@endlink[0]{}%
\providecommand \url  [0]{\begingroup\@sanitize@url \@url }%
\providecommand \@url [1]{\endgroup\@href {#1}{\urlprefix }}%
\providecommand \urlprefix  [0]{URL }%
\providecommand \Eprint [0]{\href }%
\providecommand \doibase [0]{http://dx.doi.org/}%
\providecommand \selectlanguage [0]{\@gobble}%
\providecommand \bibinfo  [0]{\@secondoftwo}%
\providecommand \bibfield  [0]{\@secondoftwo}%
\providecommand \translation [1]{[#1]}%
\providecommand \BibitemOpen [0]{}%
\providecommand \bibitemStop [0]{}%
\providecommand \bibitemNoStop [0]{.\EOS\space}%
\providecommand \EOS [0]{\spacefactor3000\relax}%
\providecommand \BibitemShut  [1]{\csname bibitem#1\endcsname}%
\let\auto@bib@innerbib\@empty
\bibitem [{\citenamefont {Debenedetti}\ and\ \citenamefont {Stillinger}(2001)}]{Debenedetti2001sla}%
  \BibitemOpen
  \bibfield  {author} {\bibinfo {author} {\bibfnamefont {P.~G.}\ \bibnamefont {Debenedetti}}\ and\ \bibinfo {author} {\bibfnamefont {F.~H.}\ \bibnamefont {Stillinger}},\ }\enquote {\bibinfo {title} {{Supercooled liquids and the glass transition}},}\ \href {\doibase 10.1038/35065704} {\bibfield  {journal} {\bibinfo  {journal} {Nature}\ }\textbf {\bibinfo {volume} {410}},\ \bibinfo {pages} {259} (\bibinfo {year} {2001})}\BibitemShut {NoStop}%
\bibitem [{\citenamefont {Binder}\ and\ \citenamefont {Young}(1986)}]{Binder1986sge}%
  \BibitemOpen
  \bibfield  {author} {\bibinfo {author} {\bibfnamefont {K.}~\bibnamefont {Binder}}\ and\ \bibinfo {author} {\bibfnamefont {A.~P.}\ \bibnamefont {Young}},\ }\enquote {\bibinfo {title} {{Spin glasses: Experimental facts, theoretical concepts, and open questions}},}\ \href {\doibase 10.1103/revmodphys.58.801} {\bibfield  {journal} {\bibinfo  {journal} {Rev. Mod. Phys.}\ }\textbf {\bibinfo {volume} {58}},\ \bibinfo {pages} {801} (\bibinfo {year} {1986})}\BibitemShut {NoStop}%
\bibitem [{\citenamefont {Parisi}(1979)}]{Parisi1979ino}%
  \BibitemOpen
  \bibfield  {author} {\bibinfo {author} {\bibfnamefont {G.}~\bibnamefont {Parisi}},\ }\enquote {\bibinfo {title} {{Infinite Number of Order Parameters for Spin-Glasses}},}\ \href {\doibase 10.1103/physrevlett.43.1754} {\bibfield  {journal} {\bibinfo  {journal} {Phys. Rev. Lett.}\ }\textbf {\bibinfo {volume} {43}},\ \bibinfo {pages} {1754} (\bibinfo {year} {1979})}\BibitemShut {NoStop}%
\bibitem [{\citenamefont {M\'ezard}\ \emph {et~al.}(1984{\natexlab{a}})\citenamefont {M\'ezard}, \citenamefont {Parisi}, \citenamefont {Sourlas}, \citenamefont {Toulouse},\ and\ \citenamefont {Virasoro}}]{Mezard1984not}%
  \BibitemOpen
  \bibfield  {author} {\bibinfo {author} {\bibfnamefont {M.}~\bibnamefont {M\'ezard}}, \bibinfo {author} {\bibfnamefont {G.}~\bibnamefont {Parisi}}, \bibinfo {author} {\bibfnamefont {N.}~\bibnamefont {Sourlas}}, \bibinfo {author} {\bibfnamefont {G.}~\bibnamefont {Toulouse}}, \ and\ \bibinfo {author} {\bibfnamefont {M.}~\bibnamefont {Virasoro}},\ }\enquote {\bibinfo {title} {{Nature of the Spin-Glass Phase}},}\ \href {\doibase 10.1103/physrevlett.52.1156} {\bibfield  {journal} {\bibinfo  {journal} {Phys. Rev. Lett.}\ }\textbf {\bibinfo {volume} {52}},\ \bibinfo {pages} {1156} (\bibinfo {year} {1984}{\natexlab{a}})}\BibitemShut {NoStop}%
\bibitem [{\citenamefont {Rammal}\ \emph {et~al.}(1986)\citenamefont {Rammal}, \citenamefont {Toulouse},\ and\ \citenamefont {Virasoro}}]{Rammal1986ufp}%
  \BibitemOpen
  \bibfield  {author} {\bibinfo {author} {\bibfnamefont {R.}~\bibnamefont {Rammal}}, \bibinfo {author} {\bibfnamefont {G.}~\bibnamefont {Toulouse}}, \ and\ \bibinfo {author} {\bibfnamefont {M.~A.}\ \bibnamefont {Virasoro}},\ }\enquote {\bibinfo {title} {{Ultrametricity for physicists}},}\ \href {\doibase 10.1103/revmodphys.58.765} {\bibfield  {journal} {\bibinfo  {journal} {Rev. Mod. Phys.}\ }\textbf {\bibinfo {volume} {58}},\ \bibinfo {pages} {765} (\bibinfo {year} {1986})}\BibitemShut {NoStop}%
\bibitem [{\citenamefont {Charbonneau}\ \emph {et~al.}(2023)\citenamefont {Charbonneau}, \citenamefont {Marinari}, \citenamefont {M\'{e}zard}, \citenamefont {Parisi}, \citenamefont {Ricci-Tersenghi}, \citenamefont {Sicuro},\ and\ \citenamefont {Zamponi}}]{Charbonneau2023sgt}%
  \BibitemOpen
  \bibfield  {author} {\bibinfo {author} {\bibfnamefont {P.}~\bibnamefont {Charbonneau}}, \bibinfo {author} {\bibfnamefont {E.}~\bibnamefont {Marinari}}, \bibinfo {author} {\bibfnamefont {M.}~\bibnamefont {M\'{e}zard}}, \bibinfo {author} {\bibfnamefont {G.}~\bibnamefont {Parisi}}, \bibinfo {author} {\bibfnamefont {F.}~\bibnamefont {Ricci-Tersenghi}}, \bibinfo {author} {\bibfnamefont {G.}~\bibnamefont {Sicuro}}, \ and\ \bibinfo {author} {\bibfnamefont {F.}~\bibnamefont {Zamponi}},\ }\href {\doibase https://doi.org/10.1142/13341} {\emph {\bibinfo {title} {{Spin Glass Theory and Far Beyond}}}}\ (\bibinfo  {publisher} {World Scientific},\ \bibinfo {year} {2023})\BibitemShut {NoStop}%
\bibitem [{\citenamefont {Kroeze}\ \emph {et~al.}(2025)\citenamefont {Kroeze}, \citenamefont {Marsh}, \citenamefont {Atri~Schuller}, \citenamefont {Hunt}, \citenamefont {Bourzutschky}, \citenamefont {Winer}, \citenamefont {Gopalakrishnan}, \citenamefont {Keeling},\ and\ \citenamefont {Lev}}]{Kroeze2025dor}%
  \BibitemOpen
  \bibfield  {author} {\bibinfo {author} {\bibfnamefont {R.~M.}\ \bibnamefont {Kroeze}}, \bibinfo {author} {\bibfnamefont {B.~P.}\ \bibnamefont {Marsh}}, \bibinfo {author} {\bibfnamefont {D.}~\bibnamefont {Atri~Schuller}}, \bibinfo {author} {\bibfnamefont {H.~S.}\ \bibnamefont {Hunt}}, \bibinfo {author} {\bibfnamefont {A.~N.}\ \bibnamefont {Bourzutschky}}, \bibinfo {author} {\bibfnamefont {M.}~\bibnamefont {Winer}}, \bibinfo {author} {\bibfnamefont {S.}~\bibnamefont {Gopalakrishnan}}, \bibinfo {author} {\bibfnamefont {J.}~\bibnamefont {Keeling}}, \ and\ \bibinfo {author} {\bibfnamefont {B.~L.}\ \bibnamefont {Lev}},\ }\enquote {\bibinfo {title} {{Directly observing replica symmetry breaking in a vector quantum-optical spin glass}},}\ \href {\doibase 10.1126/science.adu7710} {\bibfield  {journal} {\bibinfo  {journal} {Science}\ }\textbf {\bibinfo {volume} {389}},\ \bibinfo {pages} {1122} (\bibinfo {year} {2025})}\BibitemShut {NoStop}%
\bibitem [{\citenamefont {Marsh}\ \emph {et~al.}(2025)\citenamefont {Marsh}, \citenamefont {Schuller}, \citenamefont {Ji}, \citenamefont {Hunt}, \citenamefont {Socolof}, \citenamefont {Bowman}, \citenamefont {Keeling},\ and\ \citenamefont {Lev}}]{Marsh2025mcq}%
  \BibitemOpen
  \bibfield  {author} {\bibinfo {author} {\bibfnamefont {B.~P.}\ \bibnamefont {Marsh}}, \bibinfo {author} {\bibfnamefont {D.~A.}\ \bibnamefont {Schuller}}, \bibinfo {author} {\bibfnamefont {Y.}~\bibnamefont {Ji}}, \bibinfo {author} {\bibfnamefont {H.~S.}\ \bibnamefont {Hunt}}, \bibinfo {author} {\bibfnamefont {G.~Z.}\ \bibnamefont {Socolof}}, \bibinfo {author} {\bibfnamefont {D.~P.}\ \bibnamefont {Bowman}}, \bibinfo {author} {\bibfnamefont {J.}~\bibnamefont {Keeling}}, \ and\ \bibinfo {author} {\bibfnamefont {B.~L.}\ \bibnamefont {Lev}},\ }\enquote {\bibinfo {title} {{Multimode Cavity QED Ising Spin Glass}},}\ \href {https://link.aps.org/doi/10.1103/x19r-pzyb} {\bibfield  {journal} {\bibinfo  {journal} {Phys. Rev. Lett.}\ }\textbf {\bibinfo {volume} {135}},\ \bibinfo {pages} {160403} (\bibinfo {year} {2025})}\BibitemShut {NoStop}%
\bibitem [{\citenamefont {Ghofraniha}\ \emph {et~al.}(2026)\citenamefont {Ghofraniha}, \citenamefont {Gomes~C{\^{a}}mara}, \citenamefont {Ferretti}, \citenamefont {Gentilini}, \citenamefont {Da~Silva},\ and\ \citenamefont {Conti}}]{Ghofraniha2026uae}%
  \BibitemOpen
  \bibfield  {author} {\bibinfo {author} {\bibfnamefont {N.}~\bibnamefont {Ghofraniha}}, \bibinfo {author} {\bibfnamefont {J.}~\bibnamefont {Gomes~C{\^{a}}mara}}, \bibinfo {author} {\bibfnamefont {S.}~\bibnamefont {Ferretti}}, \bibinfo {author} {\bibfnamefont {S.}~\bibnamefont {Gentilini}}, \bibinfo {author} {\bibfnamefont {D.}~\bibnamefont {Da~Silva}}, \ and\ \bibinfo {author} {\bibfnamefont {C.}~\bibnamefont {Conti}},\ }\enquote {\bibinfo {title} {{Ultrametricity and energy landscape in photonic spin glasses}},}\ \href {https://doi.org/10.1103/b3py-tyv8} {\bibfield  {journal} {\bibinfo  {journal} {Physical Review Research}\ }\textbf {\bibinfo {volume} {8}} (\bibinfo {year} {2026})}\BibitemShut {NoStop}%
\bibitem [{\citenamefont {Weeks}\ \emph {et~al.}(2000)\citenamefont {Weeks}, \citenamefont {Crocker}, \citenamefont {Levitt}, \citenamefont {Schofield},\ and\ \citenamefont {Weitz}}]{Weeks2000tdi}%
  \BibitemOpen
  \bibfield  {author} {\bibinfo {author} {\bibfnamefont {E.~R.}\ \bibnamefont {Weeks}}, \bibinfo {author} {\bibfnamefont {J.~C.}\ \bibnamefont {Crocker}}, \bibinfo {author} {\bibfnamefont {A.~C.}\ \bibnamefont {Levitt}}, \bibinfo {author} {\bibfnamefont {A.}~\bibnamefont {Schofield}}, \ and\ \bibinfo {author} {\bibfnamefont {D.~A.}\ \bibnamefont {Weitz}},\ }\enquote {\bibinfo {title} {{Three-Dimensional Direct Imaging of Structural Relaxation Near the Colloidal Glass Transition}},}\ \href {\doibase 10.1126/science.287.5453.627} {\bibfield  {journal} {\bibinfo  {journal} {Science}\ }\textbf {\bibinfo {volume} {287}},\ \bibinfo {pages} {627} (\bibinfo {year} {2000})}\BibitemShut {NoStop}%
\bibitem [{\citenamefont {Saccone}\ \emph {et~al.}(2022)\citenamefont {Saccone}, \citenamefont {Caravelli}, \citenamefont {Hofhuis}, \citenamefont {Parchenko}, \citenamefont {Birkh\"olzer}, \citenamefont {Dhuey}, \citenamefont {Kleibert}, \citenamefont {van Dijken}, \citenamefont {Nisoli},\ and\ \citenamefont {Farhan}}]{Saccone2022doo}%
  \BibitemOpen
  \bibfield  {author} {\bibinfo {author} {\bibfnamefont {M.}~\bibnamefont {Saccone}}, \bibinfo {author} {\bibfnamefont {F.}~\bibnamefont {Caravelli}}, \bibinfo {author} {\bibfnamefont {K.}~\bibnamefont {Hofhuis}}, \bibinfo {author} {\bibfnamefont {S.}~\bibnamefont {Parchenko}}, \bibinfo {author} {\bibfnamefont {Y.~A.}\ \bibnamefont {Birkh\"olzer}}, \bibinfo {author} {\bibfnamefont {S.}~\bibnamefont {Dhuey}}, \bibinfo {author} {\bibfnamefont {A.}~\bibnamefont {Kleibert}}, \bibinfo {author} {\bibfnamefont {S.}~\bibnamefont {van Dijken}}, \bibinfo {author} {\bibfnamefont {C.}~\bibnamefont {Nisoli}}, \ and\ \bibinfo {author} {\bibfnamefont {A.}~\bibnamefont {Farhan}},\ }\enquote {\bibinfo {title} {{Direct observation of a dynamical glass transition in a nanomagnetic artificial Hopfield network}},}\ \href {\doibase 10.1038/s41567-022-01538-7} {\bibfield  {journal} {\bibinfo  {journal} {Nat. Phys.}\ }\textbf {\bibinfo {volume} {18}},\ \bibinfo {pages} {517} (\bibinfo {year} {2022})}\BibitemShut {NoStop}%
\bibitem [{\citenamefont {Marsh}\ \emph {et~al.}(2026)\citenamefont {Marsh}, \citenamefont {Schuller}, \citenamefont {Ji}, \citenamefont {Hunt}, \citenamefont {Ganguli}, \citenamefont {Gopalakrishnan}, \citenamefont {Keeling},\ and\ \citenamefont {Lev}}]{Marsh2026ham}%
  \BibitemOpen
  \bibfield  {author} {\bibinfo {author} {\bibfnamefont {B.~P.}\ \bibnamefont {Marsh}}, \bibinfo {author} {\bibfnamefont {D.~A.}\ \bibnamefont {Schuller}}, \bibinfo {author} {\bibfnamefont {Y.}~\bibnamefont {Ji}}, \bibinfo {author} {\bibfnamefont {H.~S.}\ \bibnamefont {Hunt}}, \bibinfo {author} {\bibfnamefont {S.}~\bibnamefont {Ganguli}}, \bibinfo {author} {\bibfnamefont {S.}~\bibnamefont {Gopalakrishnan}}, \bibinfo {author} {\bibfnamefont {J.}~\bibnamefont {Keeling}}, \ and\ \bibinfo {author} {\bibfnamefont {B.~L.}\ \bibnamefont {Lev}},\ }\enquote {\bibinfo {title} {{High-capacity associative memory in a quantum-optical spin glass}},}\ \href {https://doi.org/10.1126/science.aec3917} {\bibfield  {journal} {\bibinfo  {journal} {Science}\ } (\bibinfo {year} {2026})}\BibitemShut {NoStop}%
\bibitem [{\citenamefont {Katzgraber}\ and\ \citenamefont {Hartmann}(2009)}]{Katzgraber2009uac}%
  \BibitemOpen
  \bibfield  {author} {\bibinfo {author} {\bibfnamefont {H.~G.}\ \bibnamefont {Katzgraber}}\ and\ \bibinfo {author} {\bibfnamefont {A.~K.}\ \bibnamefont {Hartmann}},\ }\enquote {\bibinfo {title} {{Ultrametricity and Clustering of States in Spin Glasses: A One-Dimensional View}},}\ \href {\doibase 10.1103/physrevlett.102.037207} {\bibfield  {journal} {\bibinfo  {journal} {Phys. Rev. Lett.}\ }\textbf {\bibinfo {volume} {102}},\ \bibinfo {pages} {037207} (\bibinfo {year} {2009})}\BibitemShut {NoStop}%
\bibitem [{\citenamefont {Rom\'a}\ and\ \citenamefont {Risau-Gusman}(2013)}]{Roma2013bso}%
  \BibitemOpen
  \bibfield  {author} {\bibinfo {author} {\bibfnamefont {F.}~\bibnamefont {Rom\'a}}\ and\ \bibinfo {author} {\bibfnamefont {S.}~\bibnamefont {Risau-Gusman}},\ }\enquote {\bibinfo {title} {Backbone structure of the edwards-anderson spin-glass model},}\ \href {\doibase 10.1103/PhysRevE.88.042105} {\bibfield  {journal} {\bibinfo  {journal} {Phys. Rev. E}\ }\textbf {\bibinfo {volume} {88}},\ \bibinfo {pages} {042105} (\bibinfo {year} {2013})}\BibitemShut {NoStop}%
\bibitem [{\citenamefont {Lederman}\ \emph {et~al.}(1991)\citenamefont {Lederman}, \citenamefont {Orbach}, \citenamefont {Hammann}, \citenamefont {Ocio},\ and\ \citenamefont {Vincent}}]{Lederman1991dis}%
  \BibitemOpen
  \bibfield  {author} {\bibinfo {author} {\bibfnamefont {M.}~\bibnamefont {Lederman}}, \bibinfo {author} {\bibfnamefont {R.}~\bibnamefont {Orbach}}, \bibinfo {author} {\bibfnamefont {J.~M.}\ \bibnamefont {Hammann}}, \bibinfo {author} {\bibfnamefont {M.}~\bibnamefont {Ocio}}, \ and\ \bibinfo {author} {\bibfnamefont {E.}~\bibnamefont {Vincent}},\ }\enquote {\bibinfo {title} {{Dynamics in spin glasses}},}\ \href {\doibase 10.1103/physrevb.44.7403} {\bibfield  {journal} {\bibinfo  {journal} {Phys. Rev. B}\ }\textbf {\bibinfo {volume} {44}},\ \bibinfo {pages} {7403} (\bibinfo {year} {1991})}\BibitemShut {NoStop}%
\bibitem [{\citenamefont {Vincent}(2007)}]{Vincent2007ara}%
  \BibitemOpen
  \bibfield  {author} {\bibinfo {author} {\bibfnamefont {E.}~\bibnamefont {Vincent}},\ }in\ \href {\doibase 10.1007/3-540-69684-9_2} {\emph {\bibinfo {booktitle} {Ageing and the Glass Transition}}},\ \bibinfo {series} {Lecture Notes in Physics}, Vol.\ \bibinfo {volume} {716},\ \bibinfo {editor} {edited by\ \bibinfo {editor} {\bibfnamefont {M.}~\bibnamefont {Henkel}}, \bibinfo {editor} {\bibfnamefont {M.}~\bibnamefont {Pleimling}}, \ and\ \bibinfo {editor} {\bibfnamefont {R.}~\bibnamefont {Sanctuary}}}\ (\bibinfo  {publisher} {Springer},\ \bibinfo {address} {Berlin, Heidelberg},\ \bibinfo {year} {2007})\ pp.\ \bibinfo {pages} {7--60},\ \Eprint {http://arxiv.org/abs/cond-mat/0603583} {arXiv:cond-mat/0603583} \BibitemShut {NoStop}%
\bibitem [{\citenamefont {Hopfield}(1982)}]{Hopfield1982nna}%
  \BibitemOpen
  \bibfield  {author} {\bibinfo {author} {\bibfnamefont {J.~J.}\ \bibnamefont {Hopfield}},\ }\enquote {\bibinfo {title} {{Neural networks and physical systems with emergent collective computational abilities.}}}\ \href {\doibase 10.1073/pnas.79.8.2554} {\bibfield  {journal} {\bibinfo  {journal} {Proc. Natl. Acad. Sci. U.S.A.}\ }\textbf {\bibinfo {volume} {79}},\ \bibinfo {pages} {2554} (\bibinfo {year} {1982})}\BibitemShut {NoStop}%
\bibitem [{\citenamefont {Edwards}\ and\ \citenamefont {Anderson}(1975)}]{Edwards1975tos}%
  \BibitemOpen
  \bibfield  {author} {\bibinfo {author} {\bibfnamefont {S.~F.}\ \bibnamefont {Edwards}}\ and\ \bibinfo {author} {\bibfnamefont {P.~W.}\ \bibnamefont {Anderson}},\ }\enquote {\bibinfo {title} {{Theory of spin glasses}},}\ \href {\doibase 10.1088/0305-4608/5/5/017} {\bibfield  {journal} {\bibinfo  {journal} {J. Phys. F: Met. Phys.}\ }\textbf {\bibinfo {volume} {5}},\ \bibinfo {pages} {965} (\bibinfo {year} {1975})}\BibitemShut {NoStop}%
\bibitem [{\citenamefont {Sherrington}\ and\ \citenamefont {Kirkpatrick}(1975)}]{Sherrington1975smo}%
  \BibitemOpen
  \bibfield  {author} {\bibinfo {author} {\bibfnamefont {D.}~\bibnamefont {Sherrington}}\ and\ \bibinfo {author} {\bibfnamefont {S.}~\bibnamefont {Kirkpatrick}},\ }\enquote {\bibinfo {title} {{Solvable Model of a Spin-Glass}},}\ \href {\doibase 10.1103/physrevlett.35.1792} {\bibfield  {journal} {\bibinfo  {journal} {Phys. Rev. Lett.}\ }\textbf {\bibinfo {volume} {35}},\ \bibinfo {pages} {1792} (\bibinfo {year} {1975})}\BibitemShut {NoStop}%
\bibitem [{\citenamefont {Parisi}(1983)}]{Parisi1983opf}%
  \BibitemOpen
  \bibfield  {author} {\bibinfo {author} {\bibfnamefont {G.}~\bibnamefont {Parisi}},\ }\enquote {\bibinfo {title} {{Order Parameter for Spin-Glasses}},}\ \href {\doibase 10.1103/physrevlett.50.1946} {\bibfield  {journal} {\bibinfo  {journal} {Phys. Rev. Lett.}\ }\textbf {\bibinfo {volume} {50}},\ \bibinfo {pages} {1946} (\bibinfo {year} {1983})}\BibitemShut {NoStop}%
\bibitem [{\citenamefont {Parisi}(2023)}]{Parisi2023nlm}%
  \BibitemOpen
  \bibfield  {author} {\bibinfo {author} {\bibfnamefont {G.}~\bibnamefont {Parisi}},\ }\enquote {\bibinfo {title} {{Nobel Lecture: Multiple equilibria}},}\ \href {\doibase 10.1103/revmodphys.95.030501} {\bibfield  {journal} {\bibinfo  {journal} {Rev. Mod. Phys.}\ }\textbf {\bibinfo {volume} {95}},\ \bibinfo {pages} {030501} (\bibinfo {year} {2023})}\BibitemShut {NoStop}%
\bibitem [{\citenamefont {Mezard}(2002)}]{Mezard2002aaa}%
  \BibitemOpen
  \bibfield  {author} {\bibinfo {author} {\bibfnamefont {M.}~\bibnamefont {Mezard}},\ }\enquote {\bibinfo {title} {{Analytic and Algorithmic Solution of Random Satisfiability Problems}},}\ \href {\doibase 10.1126/science.1073287} {\bibfield  {journal} {\bibinfo  {journal} {Science}\ }\textbf {\bibinfo {volume} {297}},\ \bibinfo {pages} {812} (\bibinfo {year} {2002})}\BibitemShut {NoStop}%
\bibitem [{\citenamefont {M\'ezard}\ and\ \citenamefont {Montanari}(2009)}]{Mezard2009ipa}%
  \BibitemOpen
  \bibfield  {author} {\bibinfo {author} {\bibfnamefont {M.}~\bibnamefont {M\'ezard}}\ and\ \bibinfo {author} {\bibfnamefont {A.}~\bibnamefont {Montanari}},\ }\href {\doibase 10.1093/acprof:oso/9780198570837.001.0001} {\emph {\bibinfo {title} {{Information, Physics, and Computation}}}}\ (\bibinfo  {publisher} {Oxford University Press},\ \bibinfo {year} {2009})\BibitemShut {NoStop}%
\bibitem [{\citenamefont {Yamamura}\ \emph {et~al.}(2024)\citenamefont {Yamamura}, \citenamefont {Mabuchi},\ and\ \citenamefont {Ganguli}}]{Yamamura2024gla}%
  \BibitemOpen
  \bibfield  {author} {\bibinfo {author} {\bibfnamefont {A.}~\bibnamefont {Yamamura}}, \bibinfo {author} {\bibfnamefont {H.}~\bibnamefont {Mabuchi}}, \ and\ \bibinfo {author} {\bibfnamefont {S.}~\bibnamefont {Ganguli}},\ }\enquote {\bibinfo {title} {{Geometric Landscape Annealing as an Optimization Principle Underlying the Coherent Ising Machine}},}\ \href {\doibase 10.1103/physrevx.14.031054} {\bibfield  {journal} {\bibinfo  {journal} {Phys. Rev. X}\ }\textbf {\bibinfo {volume} {14}},\ \bibinfo {pages} {031054} (\bibinfo {year} {2024})}\BibitemShut {NoStop}%
\bibitem [{\citenamefont {Ghimenti}\ \emph {et~al.}(2026)\citenamefont {Ghimenti}, \citenamefont {Sriram}, \citenamefont {Yamamura}, \citenamefont {Mabuchi},\ and\ \citenamefont {Ganguli}}]{Ghimenti2026gad}%
  \BibitemOpen
  \bibfield  {author} {\bibinfo {author} {\bibfnamefont {F.}~\bibnamefont {Ghimenti}}, \bibinfo {author} {\bibfnamefont {A.}~\bibnamefont {Sriram}}, \bibinfo {author} {\bibfnamefont {A.}~\bibnamefont {Yamamura}}, \bibinfo {author} {\bibfnamefont {H.}~\bibnamefont {Mabuchi}}, \ and\ \bibinfo {author} {\bibfnamefont {S.}~\bibnamefont {Ganguli}},\ }\enquote {\bibinfo {title} {{Geometry and dynamics of annealed optimization in the coherent Ising machine with hidden and planted solutions}},}\ \href {\doibase 10.1103/k73p-5k1w} {\bibfield  {journal} {\bibinfo  {journal} {Physical Review E}\ }\textbf {\bibinfo {volume} {113}},\ \bibinfo {pages} {054123} (\bibinfo {year} {2026})}\BibitemShut {NoStop}%
\bibitem [{Sup()}]{Supp}%
  \BibitemOpen
  \href@noop {} {}\bibinfo {note} {See Supplementary Information.}\BibitemShut {Stop}%
\bibitem [{\citenamefont {Stein}\ and\ \citenamefont {Newman}(2013)}]{Stein2013sga}%
  \BibitemOpen
  \bibfield  {author} {\bibinfo {author} {\bibfnamefont {D.~L.}\ \bibnamefont {Stein}}\ and\ \bibinfo {author} {\bibfnamefont {C.~M.}\ \bibnamefont {Newman}},\ }\href {\doibase 10.23943/princeton/9780691147338.001.0001} {\emph {\bibinfo {title} {{Spin Glasses and Complexity}}}},\ Primers in Complex Systems\ (\bibinfo  {publisher} {Princeton University Press},\ \bibinfo {year} {2013})\BibitemShut {NoStop}%
\bibitem [{\citenamefont {Fisher}\ and\ \citenamefont {Huse}(1988)}]{Fisher1988ebo}%
  \BibitemOpen
  \bibfield  {author} {\bibinfo {author} {\bibfnamefont {D.~S.}\ \bibnamefont {Fisher}}\ and\ \bibinfo {author} {\bibfnamefont {D.~A.}\ \bibnamefont {Huse}},\ }\enquote {\bibinfo {title} {{Equilibrium behavior of the spin-glass ordered phase}},}\ \href {\doibase 10.1103/physrevb.38.386} {\bibfield  {journal} {\bibinfo  {journal} {Phys. Rev. B}\ }\textbf {\bibinfo {volume} {38}},\ \bibinfo {pages} {386} (\bibinfo {year} {1988})}\BibitemShut {NoStop}%
\bibitem [{\citenamefont {Panchenko}(2013)}]{Panchenko2013tsm}%
  \BibitemOpen
  \bibfield  {author} {\bibinfo {author} {\bibfnamefont {D.}~\bibnamefont {Panchenko}},\ }\href {\doibase 10.1007/978-1-4614-6289-7} {\emph {\bibinfo {title} {{The Sherrington-Kirkpatrick Model}}}},\ \bibinfo {series} {Springer Monographs in Mathematics}, Vol.~\bibinfo {volume} {7}\ (\bibinfo  {publisher} {Springer New York},\ \bibinfo {address} {New York, NY},\ \bibinfo {year} {2013})\ pp.\ \bibinfo {pages} {1--16}\BibitemShut {NoStop}%
\bibitem [{\citenamefont {Bhatt}\ and\ \citenamefont {Young}(1989)}]{Bhatt1989uit}%
  \BibitemOpen
  \bibfield  {author} {\bibinfo {author} {\bibfnamefont {R.~N.}\ \bibnamefont {Bhatt}}\ and\ \bibinfo {author} {\bibfnamefont {A.~P.}\ \bibnamefont {Young}},\ }\enquote {\bibinfo {title} {{Ultrametricity in the infinite-range Ising spin glass}},}\ \href {\doibase 10.1088/0953-8984/1/18/005} {\bibfield  {journal} {\bibinfo  {journal} {J. Phys.: Condens. Matter}\ }\textbf {\bibinfo {volume} {1}},\ \bibinfo {pages} {2997} (\bibinfo {year} {1989})}\BibitemShut {NoStop}%
\bibitem [{\citenamefont {Katzgraber}\ \emph {et~al.}(2001)\citenamefont {Katzgraber}, \citenamefont {Palassini},\ and\ \citenamefont {Young}}]{Katzgraber2001mcs}%
  \BibitemOpen
  \bibfield  {author} {\bibinfo {author} {\bibfnamefont {H.~G.}\ \bibnamefont {Katzgraber}}, \bibinfo {author} {\bibfnamefont {M.}~\bibnamefont {Palassini}}, \ and\ \bibinfo {author} {\bibfnamefont {A.~P.}\ \bibnamefont {Young}},\ }\enquote {\bibinfo {title} {{Monte Carlo simulations of spin glasses at low temperatures}},}\ \href {\doibase 10.1103/physrevb.63.184422} {\bibfield  {journal} {\bibinfo  {journal} {Phys. Rev. B}\ }\textbf {\bibinfo {volume} {63}},\ \bibinfo {pages} {184422} (\bibinfo {year} {2001})}\BibitemShut {NoStop}%
\bibitem [{\citenamefont {Yucesoy}\ \emph {et~al.}(2012)\citenamefont {Yucesoy}, \citenamefont {Katzgraber},\ and\ \citenamefont {Machta}}]{Yucesoy2012eon}%
  \BibitemOpen
  \bibfield  {author} {\bibinfo {author} {\bibfnamefont {B.}~\bibnamefont {Yucesoy}}, \bibinfo {author} {\bibfnamefont {H.~G.}\ \bibnamefont {Katzgraber}}, \ and\ \bibinfo {author} {\bibfnamefont {J.}~\bibnamefont {Machta}},\ }\enquote {\bibinfo {title} {{Evidence of Non-Mean-Field-Like Low-Temperature Behavior in the Edwards-Anderson Spin-Glass Model}},}\ \href {\doibase 10.1103/physrevlett.109.177204} {\bibfield  {journal} {\bibinfo  {journal} {Phys. Rev. Lett.}\ }\textbf {\bibinfo {volume} {109}},\ \bibinfo {pages} {177204} (\bibinfo {year} {2012})}\BibitemShut {NoStop}%
\bibitem [{\citenamefont {H\'erisson}\ and\ \citenamefont {Ocio}(2002)}]{Herisson2002fro}%
  \BibitemOpen
  \bibfield  {author} {\bibinfo {author} {\bibfnamefont {D.}~\bibnamefont {H\'erisson}}\ and\ \bibinfo {author} {\bibfnamefont {M.}~\bibnamefont {Ocio}},\ }\enquote {\bibinfo {title} {{Fluctuation-Dissipation Ratio of a Spin Glass in the Aging Regime}},}\ \href {\doibase 10.1103/physrevlett.88.257202} {\bibfield  {journal} {\bibinfo  {journal} {Phys. Rev. Lett.}\ }\textbf {\bibinfo {volume} {88}},\ \bibinfo {pages} {257202} (\bibinfo {year} {2002})}\BibitemShut {NoStop}%
\bibitem [{\citenamefont {Cugliandolo}\ and\ \citenamefont {Kurchan}(1994)}]{Cugliandolo1994oto}%
  \BibitemOpen
  \bibfield  {author} {\bibinfo {author} {\bibfnamefont {L.~F.}\ \bibnamefont {Cugliandolo}}\ and\ \bibinfo {author} {\bibfnamefont {J.}~\bibnamefont {Kurchan}},\ }\enquote {\bibinfo {title} {On the out-of-equilibrium relaxation of the {S}herrington--{K}irkpatrick model},}\ \href {\doibase 10.1088/0305-4470/27/17/011} {\bibfield  {journal} {\bibinfo  {journal} {J. Phys. A: Math. Gen.}\ }\textbf {\bibinfo {volume} {27}},\ \bibinfo {pages} {5749} (\bibinfo {year} {1994})},\ \Eprint {http://arxiv.org/abs/cond-mat/9311016} {arXiv:cond-mat/9311016} \BibitemShut {NoStop}%
\bibitem [{\citenamefont {Franz}\ and\ \citenamefont {Ricci-Tersenghi}(2000)}]{Franz2000uit}%
  \BibitemOpen
  \bibfield  {author} {\bibinfo {author} {\bibfnamefont {S.}~\bibnamefont {Franz}}\ and\ \bibinfo {author} {\bibfnamefont {F.}~\bibnamefont {Ricci-Tersenghi}},\ }\enquote {\bibinfo {title} {{Ultrametricity in three-dimensional Edwards-Anderson spin glasses}},}\ \href {\doibase 10.1103/PhysRevE.61.1121} {\bibfield  {journal} {\bibinfo  {journal} {Phys. Rev. E}\ }\textbf {\bibinfo {volume} {61}},\ \bibinfo {pages} {1121} (\bibinfo {year} {2000})},\ \Eprint {http://arxiv.org/abs/cond-mat/9903130} {arXiv:cond-mat/9903130} \BibitemShut {NoStop}%
\bibitem [{\citenamefont {Zhang}\ \emph {et~al.}(2023)\citenamefont {Zhang}, \citenamefont {Zhang}, \citenamefont {Pang}, \citenamefont {Wang}, \citenamefont {Chen},\ and\ \citenamefont {Bao}}]{Zhang2023trs}%
  \BibitemOpen
  \bibfield  {author} {\bibinfo {author} {\bibfnamefont {L.}~\bibnamefont {Zhang}}, \bibinfo {author} {\bibfnamefont {J.}~\bibnamefont {Zhang}}, \bibinfo {author} {\bibfnamefont {F.}~\bibnamefont {Pang}}, \bibinfo {author} {\bibfnamefont {T.}~\bibnamefont {Wang}}, \bibinfo {author} {\bibfnamefont {L.}~\bibnamefont {Chen}}, \ and\ \bibinfo {author} {\bibfnamefont {X.}~\bibnamefont {Bao}},\ }\enquote {\bibinfo {title} {{Transient replica symmetry breaking in Brillouin random fiber lasers}},}\ \href {\doibase 10.1186/s43074-023-00107-2} {\bibfield  {journal} {\bibinfo  {journal} {PhotoniX}\ }\textbf {\bibinfo {volume} {4}},\ \bibinfo {pages} {33} (\bibinfo {year} {2023})}\BibitemShut {NoStop}%
\bibitem [{\citenamefont {Marsh}\ \emph {et~al.}(2021)\citenamefont {Marsh}, \citenamefont {Guo}, \citenamefont {Kroeze}, \citenamefont {Gopalakrishnan}, \citenamefont {Ganguli}, \citenamefont {Keeling},\ and\ \citenamefont {Lev}}]{Marsh2021eam}%
  \BibitemOpen
  \bibfield  {author} {\bibinfo {author} {\bibfnamefont {B.~P.}\ \bibnamefont {Marsh}}, \bibinfo {author} {\bibfnamefont {Y.}~\bibnamefont {Guo}}, \bibinfo {author} {\bibfnamefont {R.~M.}\ \bibnamefont {Kroeze}}, \bibinfo {author} {\bibfnamefont {S.}~\bibnamefont {Gopalakrishnan}}, \bibinfo {author} {\bibfnamefont {S.}~\bibnamefont {Ganguli}}, \bibinfo {author} {\bibfnamefont {J.}~\bibnamefont {Keeling}}, \ and\ \bibinfo {author} {\bibfnamefont {B.~L.}\ \bibnamefont {Lev}},\ }\enquote {\bibinfo {title} {{Enhancing Associative Memory Recall and Storage Capacity Using Confocal Cavity QED}},}\ \href {\doibase 10.1103/physrevx.11.021048} {\bibfield  {journal} {\bibinfo  {journal} {Phys. Rev. X}\ }\textbf {\bibinfo {volume} {11}},\ \bibinfo {pages} {021048} (\bibinfo {year} {2021})}\BibitemShut {NoStop}%
\bibitem [{\citenamefont {Marsh}\ \emph {et~al.}(2024)\citenamefont {Marsh}, \citenamefont {Kroeze}, \citenamefont {Ganguli}, \citenamefont {Gopalakrishnan}, \citenamefont {Keeling},\ and\ \citenamefont {Lev}}]{Marsh2024ear}%
  \BibitemOpen
  \bibfield  {author} {\bibinfo {author} {\bibfnamefont {B.~P.}\ \bibnamefont {Marsh}}, \bibinfo {author} {\bibfnamefont {R.~M.}\ \bibnamefont {Kroeze}}, \bibinfo {author} {\bibfnamefont {S.}~\bibnamefont {Ganguli}}, \bibinfo {author} {\bibfnamefont {S.}~\bibnamefont {Gopalakrishnan}}, \bibinfo {author} {\bibfnamefont {J.}~\bibnamefont {Keeling}}, \ and\ \bibinfo {author} {\bibfnamefont {B.~L.}\ \bibnamefont {Lev}},\ }\enquote {\bibinfo {title} {{Entanglement and Replica Symmetry Breaking in a Driven-Dissipative Quantum Spin Glass}},}\ \href {\doibase 10.1103/physrevx.14.011026} {\bibfield  {journal} {\bibinfo  {journal} {Phys. Rev. X}\ }\textbf {\bibinfo {volume} {14}},\ \bibinfo {pages} {011026} (\bibinfo {year} {2024})}\BibitemShut {NoStop}%
\bibitem [{\citenamefont {Hosseinabadi}\ \emph {et~al.}(2024)\citenamefont {Hosseinabadi}, \citenamefont {Chang},\ and\ \citenamefont {Marino}}]{Hosseinabadi2024ffe}%
  \BibitemOpen
  \bibfield  {author} {\bibinfo {author} {\bibfnamefont {H.}~\bibnamefont {Hosseinabadi}}, \bibinfo {author} {\bibfnamefont {D.~E.}\ \bibnamefont {Chang}}, \ and\ \bibinfo {author} {\bibfnamefont {J.}~\bibnamefont {Marino}},\ }\enquote {\bibinfo {title} {{Far from equilibrium field theory for strongly coupled light and matter: Dynamics of frustrated multimode cavity QED}},}\ \href {\doibase 10.1103/physrevresearch.6.043314} {\bibfield  {journal} {\bibinfo  {journal} {Phys. Rev. Research}\ }\textbf {\bibinfo {volume} {6}},\ \bibinfo {pages} {043314} (\bibinfo {year} {2024})}\BibitemShut {NoStop}%
\bibitem [{\citenamefont {Hagberg}\ \emph {et~al.}(2008)\citenamefont {Hagberg}, \citenamefont {Schult},\ and\ \citenamefont {Swart}}]{Hagberg2008ens}%
  \BibitemOpen
  \bibfield  {author} {\bibinfo {author} {\bibfnamefont {A.~A.}\ \bibnamefont {Hagberg}}, \bibinfo {author} {\bibfnamefont {D.~A.}\ \bibnamefont {Schult}}, \ and\ \bibinfo {author} {\bibfnamefont {P.~J.}\ \bibnamefont {Swart}},\ }in\ \href@noop {} {\emph {\bibinfo {booktitle} {Proceedings of the 7th Python in Science Conference}}},\ \bibinfo {editor} {edited by\ \bibinfo {editor} {\bibfnamefont {G.}~\bibnamefont {Varoquaux}}, \bibinfo {editor} {\bibfnamefont {T.}~\bibnamefont {Vaught}}, \ and\ \bibinfo {editor} {\bibfnamefont {J.}~\bibnamefont {Millman}}}\ (\bibinfo {address} {Pasadena, CA USA},\ \bibinfo {year} {2008})\ pp.\ \bibinfo {pages} {11 -- 15}\BibitemShut {NoStop}%
\bibitem [{\citenamefont {Guo}\ \emph {et~al.}(2019{\natexlab{a}})\citenamefont {Guo}, \citenamefont {Vaidya}, \citenamefont {Kroeze}, \citenamefont {Lunney}, \citenamefont {Lev},\ and\ \citenamefont {Keeling}}]{Guo2019eab}%
  \BibitemOpen
  \bibfield  {author} {\bibinfo {author} {\bibfnamefont {Y.}~\bibnamefont {Guo}}, \bibinfo {author} {\bibfnamefont {V.~D.}\ \bibnamefont {Vaidya}}, \bibinfo {author} {\bibfnamefont {R.~M.}\ \bibnamefont {Kroeze}}, \bibinfo {author} {\bibfnamefont {R.~A.}\ \bibnamefont {Lunney}}, \bibinfo {author} {\bibfnamefont {B.~L.}\ \bibnamefont {Lev}}, \ and\ \bibinfo {author} {\bibfnamefont {J.}~\bibnamefont {Keeling}},\ }\enquote {\bibinfo {title} {{Emergent and broken symmetries of atomic self-organization arising from Gouy phase shifts in multimode cavity QED}},}\ \href {\doibase 10.1103/physreva.99.053818} {\bibfield  {journal} {\bibinfo  {journal} {Phys. Rev. A}\ }\textbf {\bibinfo {volume} {99}},\ \bibinfo {pages} {053818} (\bibinfo {year} {2019}{\natexlab{a}})}\BibitemShut {NoStop}%
\bibitem [{\citenamefont {Kirton}\ \emph {et~al.}(2018)\citenamefont {Kirton}, \citenamefont {Roses}, \citenamefont {Keeling},\ and\ \citenamefont {Dalla~Torre}}]{Kirton2018itt}%
  \BibitemOpen
  \bibfield  {author} {\bibinfo {author} {\bibfnamefont {P.}~\bibnamefont {Kirton}}, \bibinfo {author} {\bibfnamefont {M.~M.}\ \bibnamefont {Roses}}, \bibinfo {author} {\bibfnamefont {J.}~\bibnamefont {Keeling}}, \ and\ \bibinfo {author} {\bibfnamefont {E.~G.}\ \bibnamefont {Dalla~Torre}},\ }\enquote {\bibinfo {title} {{Introduction to the Dicke Model: From Equilibrium to Nonequilibrium, and Vice Versa}},}\ \href {\doibase 10.1002/qute.201800043} {\bibfield  {journal} {\bibinfo  {journal} {Adv. Quantum Technol.}\ }\textbf {\bibinfo {volume} {2}},\ \bibinfo {pages} {1800043} (\bibinfo {year} {2018})}\BibitemShut {NoStop}%
\bibitem [{\citenamefont {Mivehvar}\ \emph {et~al.}(2021)\citenamefont {Mivehvar}, \citenamefont {Piazza}, \citenamefont {Donner},\ and\ \citenamefont {Ritsch}}]{Mivehvar2021cqw}%
  \BibitemOpen
  \bibfield  {author} {\bibinfo {author} {\bibfnamefont {F.}~\bibnamefont {Mivehvar}}, \bibinfo {author} {\bibfnamefont {F.}~\bibnamefont {Piazza}}, \bibinfo {author} {\bibfnamefont {T.}~\bibnamefont {Donner}}, \ and\ \bibinfo {author} {\bibfnamefont {H.}~\bibnamefont {Ritsch}},\ }\enquote {\bibinfo {title} {{Cavity QED with quantum gases: new paradigms in many-body physics}},}\ \href {\doibase 10.1080/00018732.2021.1969727} {\bibfield  {journal} {\bibinfo  {journal} {Adv. Phys.}\ }\textbf {\bibinfo {volume} {70}},\ \bibinfo {pages} {1} (\bibinfo {year} {2021})}\BibitemShut {NoStop}%
\bibitem [{\citenamefont {Guo}\ \emph {et~al.}(2019{\natexlab{b}})\citenamefont {Guo}, \citenamefont {Kroeze}, \citenamefont {Vaidya}, \citenamefont {Keeling},\ and\ \citenamefont {Lev}}]{Guo2019spa}%
  \BibitemOpen
  \bibfield  {author} {\bibinfo {author} {\bibfnamefont {Y.}~\bibnamefont {Guo}}, \bibinfo {author} {\bibfnamefont {R.~M.}\ \bibnamefont {Kroeze}}, \bibinfo {author} {\bibfnamefont {V.~D.}\ \bibnamefont {Vaidya}}, \bibinfo {author} {\bibfnamefont {J.}~\bibnamefont {Keeling}}, \ and\ \bibinfo {author} {\bibfnamefont {B.~L.}\ \bibnamefont {Lev}},\ }\enquote {\bibinfo {title} {{Sign-Changing Photon-Mediated Atom Interactions in Multimode Cavity Quantum Electrodynamics}},}\ \href {\doibase 10.1103/physrevlett.122.193601} {\bibfield  {journal} {\bibinfo  {journal} {Phys. Rev. Lett.}\ }\textbf {\bibinfo {volume} {122}},\ \bibinfo {pages} {193601} (\bibinfo {year} {2019}{\natexlab{b}})}\BibitemShut {NoStop}%
\bibitem [{\citenamefont {Schuller}\ \emph {et~al.}(2026)\citenamefont {Schuller}, \citenamefont {Bowman}, \citenamefont {Socolof}, \citenamefont {Kuroda}, \citenamefont {Marsh}, \citenamefont {Ganguli}, \citenamefont {Gopalakrishnan}, \citenamefont {Keeling},\ and\ \citenamefont {Lev}}]{AtriSchuller2026science}%
  \BibitemOpen
  \bibfield  {author} {\bibinfo {author} {\bibfnamefont {D.~A.}\ \bibnamefont {Schuller}}, \bibinfo {author} {\bibfnamefont {D.~P.}\ \bibnamefont {Bowman}}, \bibinfo {author} {\bibfnamefont {G.~Z.}\ \bibnamefont {Socolof}}, \bibinfo {author} {\bibfnamefont {R.}~\bibnamefont {Kuroda}}, \bibinfo {author} {\bibfnamefont {B.~P.}\ \bibnamefont {Marsh}}, \bibinfo {author} {\bibfnamefont {S.}~\bibnamefont {Ganguli}}, \bibinfo {author} {\bibfnamefont {S.}~\bibnamefont {Gopalakrishnan}}, \bibinfo {author} {\bibfnamefont {J.}~\bibnamefont {Keeling}}, \ and\ \bibinfo {author} {\bibfnamefont {B.~L.}\ \bibnamefont {Lev}},\ }\href@noop {} {\enquote {\bibinfo {title} {In preparation},}\ } (\bibinfo {year} {2026})\BibitemShut {NoStop}%
\bibitem [{\citenamefont {Gaudio}\ \emph {et~al.}(2026)\citenamefont {Gaudio}, \citenamefont {Ghimenti},\ and\ \citenamefont {Ganguli}}]{Gaudio2026spr}%
  \BibitemOpen
  \bibfield  {author} {\bibinfo {author} {\bibfnamefont {M.~D.}\ \bibnamefont {Gaudio}}, \bibinfo {author} {\bibfnamefont {F.}~\bibnamefont {Ghimenti}}, \ and\ \bibinfo {author} {\bibfnamefont {S.}~\bibnamefont {Ganguli}},\ }\enquote {\bibinfo {title} {{Short-term plasticity recalls forgotten memories through a trampoline mechanism}},}\ \href {https://arxiv.org/abs/2511.22848} {\  (\bibinfo {year} {2026})},\ \Eprint {http://arxiv.org/abs/arXiv:2511.22848} {arXiv:2511.22848} \BibitemShut {NoStop}%
\bibitem [{\citenamefont {M\'ezard}\ \emph {et~al.}(1984{\natexlab{b}})\citenamefont {M\'ezard}, \citenamefont {Parisi}, \citenamefont {Sourlas}, \citenamefont {Toulouse},\ and\ \citenamefont {Virasoro}}]{Mezard1984rsb}%
  \BibitemOpen
  \bibfield  {author} {\bibinfo {author} {\bibfnamefont {M.}~\bibnamefont {M\'ezard}}, \bibinfo {author} {\bibfnamefont {G.}~\bibnamefont {Parisi}}, \bibinfo {author} {\bibfnamefont {N.}~\bibnamefont {Sourlas}}, \bibinfo {author} {\bibfnamefont {G.}~\bibnamefont {Toulouse}}, \ and\ \bibinfo {author} {\bibfnamefont {M.}~\bibnamefont {Virasoro}},\ }\enquote {\bibinfo {title} {{Replica symmetry breaking and the nature of the spin glass phase}},}\ \href {\doibase 10.1051/jphys:01984004505084300} {\bibfield  {journal} {\bibinfo  {journal} {J. Phys. France}\ }\textbf {\bibinfo {volume} {45}},\ \bibinfo {pages} {843} (\bibinfo {year} {1984}{\natexlab{b}})}\BibitemShut {NoStop}%
\bibitem [{\citenamefont {Young}(1983)}]{Young1983ddo}%
  \BibitemOpen
  \bibfield  {author} {\bibinfo {author} {\bibfnamefont {A.~P.}\ \bibnamefont {Young}},\ }\enquote {\bibinfo {title} {{Direct Determination of the Probability Distribution for the Spin-Glass Order Parameter}},}\ \href {\doibase 10.1103/physrevlett.51.1206} {\bibfield  {journal} {\bibinfo  {journal} {Phys. Rev. Lett.}\ }\textbf {\bibinfo {volume} {51}},\ \bibinfo {pages} {1206} (\bibinfo {year} {1983})}\BibitemShut {NoStop}%
\bibitem [{\citenamefont {Rom\'a}\ \emph {et~al.}(2010)\citenamefont {Rom\'a}, \citenamefont {Risau-Gusman}, \citenamefont {Ramirez-Pastor}, \citenamefont {Nieto},\ and\ \citenamefont {Vogel}}]{Roma2010gst}%
  \BibitemOpen
  \bibfield  {author} {\bibinfo {author} {\bibfnamefont {F.}~\bibnamefont {Rom\'a}}, \bibinfo {author} {\bibfnamefont {S.}~\bibnamefont {Risau-Gusman}}, \bibinfo {author} {\bibfnamefont {A.~J.}\ \bibnamefont {Ramirez-Pastor}}, \bibinfo {author} {\bibfnamefont {F.}~\bibnamefont {Nieto}}, \ and\ \bibinfo {author} {\bibfnamefont {E.~E.}\ \bibnamefont {Vogel}},\ }\enquote {\bibinfo {title} {Ground-state topology of the edwards-anderson $\ifmmode\pm\else\textpm\fi{}j$ spin glass model},}\ \href {\doibase 10.1103/PhysRevB.82.214401} {\bibfield  {journal} {\bibinfo  {journal} {Phys. Rev. B}\ }\textbf {\bibinfo {volume} {82}},\ \bibinfo {pages} {214401} (\bibinfo {year} {2010})}\BibitemShut {NoStop}%
\bibitem [{\citenamefont {Rom\'a}(2021)}]{Roma2021ctu}%
  \BibitemOpen
  \bibfield  {author} {\bibinfo {author} {\bibfnamefont {F.}~\bibnamefont {Rom\'a}},\ }\enquote {\bibinfo {title} {Changing the universality class of the three-dimensional edwards-anderson spin-glass model by selective bond dilution},}\ \href {\doibase 10.1103/PhysRevB.103.064403} {\bibfield  {journal} {\bibinfo  {journal} {Phys. Rev. B}\ }\textbf {\bibinfo {volume} {103}},\ \bibinfo {pages} {064403} (\bibinfo {year} {2021})}\BibitemShut {NoStop}%
\bibitem [{\citenamefont {Rom{\'a}}\ \emph {et~al.}(2006)\citenamefont {Rom{\'a}}, \citenamefont {Bustingorry},\ and\ \citenamefont {Gleiser}}]{Roma2006sot}%
  \BibitemOpen
  \bibfield  {author} {\bibinfo {author} {\bibfnamefont {F.}~\bibnamefont {Rom{\'a}}}, \bibinfo {author} {\bibfnamefont {S.}~\bibnamefont {Bustingorry}}, \ and\ \bibinfo {author} {\bibfnamefont {P.~M.}\ \bibnamefont {Gleiser}},\ }\enquote {\bibinfo {title} {Signature of the ground-state topology in the low-temperature dynamics of spin glasses},}\ \href {\doibase 10.1103/PhysRevLett.96.167205} {\bibfield  {journal} {\bibinfo  {journal} {Phys. Rev. Lett.}\ }\textbf {\bibinfo {volume} {96}},\ \bibinfo {pages} {167205} (\bibinfo {year} {2006})},\ \Eprint {http://arxiv.org/abs/cond-mat/0511157} {arXiv:cond-mat/0511157} \BibitemShut {NoStop}%
\bibitem [{\citenamefont {Gilbert}\ \emph {et~al.}(2016)\citenamefont {Gilbert}, \citenamefont {Lao}, \citenamefont {Carrasquillo}, \citenamefont {O'Brien}, \citenamefont {Watts}, \citenamefont {Manno}, \citenamefont {Leighton}, \citenamefont {Scholl}, \citenamefont {Nisoli},\ and\ \citenamefont {Schiffer}}]{Gilbert2016erd}%
  \BibitemOpen
  \bibfield  {author} {\bibinfo {author} {\bibfnamefont {I.}~\bibnamefont {Gilbert}}, \bibinfo {author} {\bibfnamefont {Y.}~\bibnamefont {Lao}}, \bibinfo {author} {\bibfnamefont {I.}~\bibnamefont {Carrasquillo}}, \bibinfo {author} {\bibfnamefont {L.}~\bibnamefont {O'Brien}}, \bibinfo {author} {\bibfnamefont {J.~D.}\ \bibnamefont {Watts}}, \bibinfo {author} {\bibfnamefont {M.}~\bibnamefont {Manno}}, \bibinfo {author} {\bibfnamefont {C.}~\bibnamefont {Leighton}}, \bibinfo {author} {\bibfnamefont {A.}~\bibnamefont {Scholl}}, \bibinfo {author} {\bibfnamefont {C.}~\bibnamefont {Nisoli}}, \ and\ \bibinfo {author} {\bibfnamefont {P.}~\bibnamefont {Schiffer}},\ }\enquote {\bibinfo {title} {Emergent reduced dimensionality by vertex frustration in artificial spin ice},}\ \href {\doibase 10.1038/nphys3520} {\bibfield  {journal} {\bibinfo  {journal} {Nature Physics}\ }\textbf {\bibinfo {volume} {12}},\ \bibinfo {pages} {162} (\bibinfo {year} {2016})}\BibitemShut {NoStop}%
\bibitem [{\citenamefont {Manetsch}\ \emph {et~al.}(2025)\citenamefont {Manetsch}, \citenamefont {Nomura}, \citenamefont {Bataille}, \citenamefont {Lv}, \citenamefont {Leung},\ and\ \citenamefont {Endres}}]{Manetsch2025ata}%
  \BibitemOpen
  \bibfield  {author} {\bibinfo {author} {\bibfnamefont {H.~J.}\ \bibnamefont {Manetsch}}, \bibinfo {author} {\bibfnamefont {G.}~\bibnamefont {Nomura}}, \bibinfo {author} {\bibfnamefont {E.}~\bibnamefont {Bataille}}, \bibinfo {author} {\bibfnamefont {X.}~\bibnamefont {Lv}}, \bibinfo {author} {\bibfnamefont {K.~H.}\ \bibnamefont {Leung}}, \ and\ \bibinfo {author} {\bibfnamefont {M.}~\bibnamefont {Endres}},\ }\enquote {\bibinfo {title} {{A tweezer array with 6,100 highly coherent atomic qubits}},}\ \href {\doibase 10.1038/s41586-025-09641-4} {\bibfield  {journal} {\bibinfo  {journal} {Nature}\ }\textbf {\bibinfo {volume} {647}},\ \bibinfo {pages} {60} (\bibinfo {year} {2025})}\BibitemShut {NoStop}%
\bibitem [{\citenamefont {Bray}\ and\ \citenamefont {Moore}(1987)}]{Bray1987cno}%
  \BibitemOpen
  \bibfield  {author} {\bibinfo {author} {\bibfnamefont {A.~J.}\ \bibnamefont {Bray}}\ and\ \bibinfo {author} {\bibfnamefont {M.~A.}\ \bibnamefont {Moore}},\ }\enquote {\bibinfo {title} {{Chaotic Nature of the Spin-Glass Phase}},}\ \href {\doibase 10.1103/physrevlett.58.57} {\bibfield  {journal} {\bibinfo  {journal} {Phys. Rev. Lett.}\ }\textbf {\bibinfo {volume} {58}},\ \bibinfo {pages} {57} (\bibinfo {year} {1987})}\BibitemShut {NoStop}%
\bibitem [{\citenamefont {Aspelmeier}(2008)}]{Aspelmeier2008bci}%
  \BibitemOpen
  \bibfield  {author} {\bibinfo {author} {\bibfnamefont {T.}~\bibnamefont {Aspelmeier}},\ }\enquote {\bibinfo {title} {Bond chaos in the sherrington–kirkpatrick model},}\ \href {\doibase 10.1088/1751-8113/41/20/205005} {\bibfield  {journal} {\bibinfo  {journal} {Journal of Physics A: Mathematical and Theoretical}\ }\textbf {\bibinfo {volume} {41}},\ \bibinfo {pages} {205005} (\bibinfo {year} {2008})}\BibitemShut {NoStop}%
\bibitem [{\citenamefont {J\"ager}\ \emph {et~al.}(2022)\citenamefont {J\"ager}, \citenamefont {Schmit}, \citenamefont {Morigi}, \citenamefont {Holland},\ and\ \citenamefont {Betzholz}}]{Jager2022lme}%
  \BibitemOpen
  \bibfield  {author} {\bibinfo {author} {\bibfnamefont {S.~B.}\ \bibnamefont {J\"ager}}, \bibinfo {author} {\bibfnamefont {T.}~\bibnamefont {Schmit}}, \bibinfo {author} {\bibfnamefont {G.}~\bibnamefont {Morigi}}, \bibinfo {author} {\bibfnamefont {M.~J.}\ \bibnamefont {Holland}}, \ and\ \bibinfo {author} {\bibfnamefont {R.}~\bibnamefont {Betzholz}},\ }\enquote {\bibinfo {title} {{Lindblad Master Equations for Quantum Systems Coupled to Dissipative Bosonic Modes}},}\ \href {\doibase 10.1103/physrevlett.129.063601} {\bibfield  {journal} {\bibinfo  {journal} {Phys. Rev. Lett.}\ }\textbf {\bibinfo {volume} {129}},\ \bibinfo {pages} {063601} (\bibinfo {year} {2022})}\BibitemShut {NoStop}%
\bibitem [{\citenamefont {Kroeze}\ \emph {et~al.}(2023)\citenamefont {Kroeze}, \citenamefont {Marsh}, \citenamefont {Lin}, \citenamefont {Keeling},\ and\ \citenamefont {Lev}}]{Kroeze2023hcu}%
  \BibitemOpen
  \bibfield  {author} {\bibinfo {author} {\bibfnamefont {R.~M.}\ \bibnamefont {Kroeze}}, \bibinfo {author} {\bibfnamefont {B.~P.}\ \bibnamefont {Marsh}}, \bibinfo {author} {\bibfnamefont {K.-Y.}\ \bibnamefont {Lin}}, \bibinfo {author} {\bibfnamefont {J.}~\bibnamefont {Keeling}}, \ and\ \bibinfo {author} {\bibfnamefont {B.~L.}\ \bibnamefont {Lev}},\ }\enquote {\bibinfo {title} {{High Cooperativity Using a Confocal-Cavity–QED Microscope}},}\ \href {\doibase 10.1103/prxquantum.4.020326} {\bibfield  {journal} {\bibinfo  {journal} {PRX Quantum}\ }\textbf {\bibinfo {volume} {4}},\ \bibinfo {pages} {020326} (\bibinfo {year} {2023})}\BibitemShut {NoStop}%
\bibitem [{\citenamefont {Murtagh}\ and\ \citenamefont {Contreras}(2011)}]{Murtagh2011afh}%
  \BibitemOpen
  \bibfield  {author} {\bibinfo {author} {\bibfnamefont {F.}~\bibnamefont {Murtagh}}\ and\ \bibinfo {author} {\bibfnamefont {P.}~\bibnamefont {Contreras}},\ }\enquote {\bibinfo {title} {{Algorithms for hierarchical clustering: an overview}},}\ \href {\doibase 10.1002/widm.53} {\bibfield  {journal} {\bibinfo  {journal} {WIREs Data Min \& Knowl}\ }\textbf {\bibinfo {volume} {2}},\ \bibinfo {pages} {86} (\bibinfo {year} {2011})}\BibitemShut {NoStop}%
\bibitem [{\citenamefont {Bar-Joseph}\ \emph {et~al.}(2001)\citenamefont {Bar-Joseph}, \citenamefont {Gifford},\ and\ \citenamefont {Jaakkola}}]{Bar-Joseph2001fol}%
  \BibitemOpen
  \bibfield  {author} {\bibinfo {author} {\bibfnamefont {Z.}~\bibnamefont {Bar-Joseph}}, \bibinfo {author} {\bibfnamefont {D.~K.}\ \bibnamefont {Gifford}}, \ and\ \bibinfo {author} {\bibfnamefont {T.~S.}\ \bibnamefont {Jaakkola}},\ }\enquote {\bibinfo {title} {{Fast optimal leaf ordering for hierarchical clustering}},}\ \href {\doibase 10.1093/bioinformatics/17.suppl_1.s22} {\bibfield  {journal} {\bibinfo  {journal} {Bioinformatics}\ }\textbf {\bibinfo {volume} {17}},\ \bibinfo {pages} {S22} (\bibinfo {year} {2001})}\BibitemShut {NoStop}%
\bibitem [{\citenamefont {Manning}\ \emph {et~al.}(2008)\citenamefont {Manning}, \citenamefont {Raghavan},\ and\ \citenamefont {Schütze}}]{Manning2008iti}%
  \BibitemOpen
  \bibfield  {author} {\bibinfo {author} {\bibfnamefont {C.~D.}\ \bibnamefont {Manning}}, \bibinfo {author} {\bibfnamefont {P.}~\bibnamefont {Raghavan}}, \ and\ \bibinfo {author} {\bibfnamefont {H.}~\bibnamefont {Schütze}},\ }\href@noop {} {\emph {\bibinfo {title} {Introduction to Information Retrieval}}}\ (\bibinfo  {publisher} {Cambridge University Press},\ \bibinfo {year} {2008})\ pp.\ \bibinfo {pages} {126--127}\BibitemShut {NoStop}%
\bibitem [{\citenamefont {Zahl}(1977)}]{Zahl1977jai}%
  \BibitemOpen
  \bibfield  {author} {\bibinfo {author} {\bibfnamefont {S.}~\bibnamefont {Zahl}},\ }\enquote {\bibinfo {title} {{Jackknifing An Index of Diversity}},}\ \href {\doibase 10.2307/1936227} {\bibfield  {journal} {\bibinfo  {journal} {Ecology}\ }\textbf {\bibinfo {volume} {58}},\ \bibinfo {pages} {907} (\bibinfo {year} {1977})}\BibitemShut {NoStop}%
\bibitem [{\citenamefont {Vaidya}\ \emph {et~al.}(2018)\citenamefont {Vaidya}, \citenamefont {Guo}, \citenamefont {Kroeze}, \citenamefont {Ballantine}, \citenamefont {Koll\'{a}r}, \citenamefont {Keeling},\ and\ \citenamefont {Lev}}]{Vaidya2018tpa}%
  \BibitemOpen
  \bibfield  {author} {\bibinfo {author} {\bibfnamefont {V.~D.}\ \bibnamefont {Vaidya}}, \bibinfo {author} {\bibfnamefont {Y.}~\bibnamefont {Guo}}, \bibinfo {author} {\bibfnamefont {R.~M.}\ \bibnamefont {Kroeze}}, \bibinfo {author} {\bibfnamefont {K.~E.}\ \bibnamefont {Ballantine}}, \bibinfo {author} {\bibfnamefont {A.~J.}\ \bibnamefont {Koll\'{a}r}}, \bibinfo {author} {\bibfnamefont {J.}~\bibnamefont {Keeling}}, \ and\ \bibinfo {author} {\bibfnamefont {B.~L.}\ \bibnamefont {Lev}},\ }\enquote {\bibinfo {title} {{Tunable-Range, Photon-Mediated Atomic Interactions in Multimode Cavity QED}},}\ \href {\doibase 10.1103/physrevx.8.011002} {\bibfield  {journal} {\bibinfo  {journal} {Phys. Rev. X}\ }\textbf {\bibinfo {volume} {8}},\ \bibinfo {pages} {011002} (\bibinfo {year} {2018})}\BibitemShut {NoStop}%
\end{thebibliography}
\end{document}